\documentclass[10pt,oneside,twocolumn,aps,prl,preprintnumbers,bibnotes10pt,superscriptaddress,amsmath,amssymb]{revtex4-2}

\usepackage{graphicx}
\usepackage{float}
\usepackage{braket}
\usepackage{bbold}
\usepackage{amsmath}
\usepackage{amsthm}
\usepackage[dvipsnames]{xcolor}
\usepackage{multirow}
\usepackage{tikz}
\usetikzlibrary{positioning}
\usetikzlibrary{decorations.pathmorphing, decorations.pathreplacing}
\usepackage{ragged2e}
\usepackage{commath}
\usepackage{comment}
\usepackage{adjustbox}
\usepackage{subfig}
\usepackage{hyperref}
\usepackage[normalem]{ulem}
\usepackage{figchild}
\usepackage{tikz}
\usepackage{subcaption}
\usetikzlibrary{decorations.pathmorphing, decorations.pathreplacing, positioning}

\newcommand{\tr}{\text{Tr}}
\newcommand{\id}{\mathbb{1}}

\newcommand{\im}{\text{Im}}
\newcommand{\Span}{\text{span}}
\newcommand{\Her}{{\rm Her}}

\newcommand{\ketbra}[2]{\ket{#1} \hspace{-1mm} \bra{#2}}
\newcommand{\var}{\Delta^2}

\newcommand{\rhoin}{\hat{\rho}_{\rm in}}
\newcommand{\rhoout}{\hat{\rho}_{\rm out}}
\newcommand{\sld}{\hat{L}_{\theta}}
\newcommand{\eq}[1]{Eq.~\eqref{#1}}
\newcommand{\ExtQfiLambda}{
\mathcal{F}_Q^{\rm \: ext} \left[\Lambda_\theta^{\otimes N}\right]
}
\newcommand{\myquote}[1]{``#1''}

\usepackage[dvipsnames]{xcolor}

\begin{document}

\title{Heisenberg-scaling precision of parameter estimation \\ with uncorrelated non-unitary encoding}

\author{Enrico Trombetti}
\affiliation{Università degli Studi di Napoli Federico II, Via Cinthia 21, 80126 Napoli, Italy.}
\affiliation{Istituto Nazionale di Ottica del Consiglio Nazionale delle Ricerche (CNR-INO), Largo Enrico Fermi 6, I-50125 Firenze, Italy.}

\author{Beatrice Donelli}
\affiliation{Istituto Nazionale di Ottica del Consiglio Nazionale delle Ricerche (CNR-INO), Largo Enrico Fermi 6, I-50125 Firenze, Italy.}

\author{Stefano Gherardini}
\affiliation{Istituto Nazionale di Ottica del Consiglio Nazionale delle Ricerche (CNR-INO), Largo Enrico Fermi 6, I-50125 Firenze, Italy.}

\date{\today}

\begin{abstract}
In this paper, we demonstrate the existence of a class of open quantum channels whose parallel and uncorrelated application to an ensemble of $N$ qubits achieves Heisenberg Scaling (HS) of the Quantum Fisher Information (QFI), quantifying the precision of estimating a parameter encoded non-unitarily. The determined class of channels comprises rank-2 random unitary channels that guarantees the HS of the extended channel QFI. Using maximally-correlated input state, the extended channel QFI is saturated by any random unitary channels belonging to such a class. The HS is reached not only asymptotically but even for finite $N$ in some parameter regions, whereby the final state after the non-unitary encoding is proven to be genuine multipartite entangled. We also discuss how the existing results of HS for non-unitary encoding can be assessed from our formalism, as well as the quantum simulability of the rank-2 random unitary channel exhibiting HS.
\end{abstract}

\maketitle

Quantum parameter estimation exploits quantum resources, such as entanglement and quantum superposition, to estimate physical quantities with a precision beyond classical limits~\cite{Helstrom1969, paris2009}. 
Its applications include atomic clocks~\cite{Ludlow2015PRA, Roslund2024}, gravimeters~\cite{kasevich1991, Bidel2018}, magnetometers~\cite{Aslam2023, Kominis2003}, thermometers~\cite{Kucsko2013, DePasquale2018, Mehboudi2019, Mitchison2020, TrombettiPRA2026}, gravitational-wave detectors~\cite{Aasi2013}, and high-precision sensing technologies~\cite{Degen2017}. 
These applications are often affected by noise, thus motivating their study in the framework of open quantum systems, as in the case of quantum batteries~\cite{campaioli_2024, donelli_2025}.

\begin{figure}
    \centering
    \subfloat[]{%
            \includegraphics[width=0.43\linewidth]{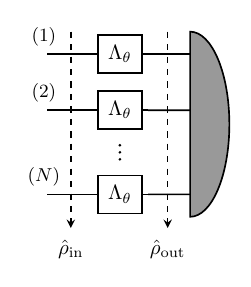}
\label{fig:parallel_strategy}
    }
    \hfill
    \subfloat[]{%
\includegraphics[width=0.53\linewidth]{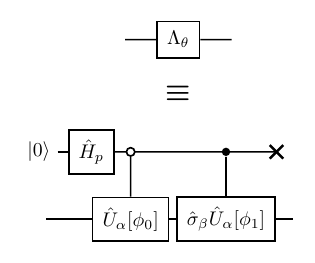}
    
    \label{fig:circuit_simulation}
    }
    \caption{(a) Parallel scheme for quantum parameter estimation. (b) Quantum circuit implementation of the random unitary channel with Kraus operators in Eq.~\eqref{eq:sq_channel}, where $\hat{H}_p = \sqrt{p} (\ketbra{0}{0} + \ketbra{1}{1}) + \sqrt{1+p}(\ketbra{0}{1} + \ketbra{1}{0})$. Since the measurement outcomes of the auxiliary qubit (top qubit) are all discarded, the resulting dynamics of the $N$ quantum probes is non-unitary.}
    \label{fig:parallel_strategy_with_random_unitary_map}
\end{figure}

A quantum parameter estimation protocol begins by encoding the parameter of interest $\theta$ into an ensemble of $N$ quantum probes' state. Processing the outcomes from measurements performed on this state allows for the inference of the parameter. Given a quantum channel $\Lambda_\theta$ acting on a single probe, the encoding of $\theta$ through $N$ {\it uncorrelated copies} of the channel
is referred to as a \textit{parallel}~\cite{quantum_metrology_giovannetti}, \textit{fast}~\cite{Ji2008}, or \textit{uncorrelated}~\cite{Kolodyski_2013} strategy; see Fig.~\ref{fig:parallel_strategy}. Particular attention has been devoted to the scaling of the estimation precision with  $N$~\cite{ZhouPRXQuantum2021}, with qubit probes being the standard setting. While separable input states lead at most to a precision that scales as $O(N^{-1/2})$, denoted as Shot-Noise Scaling (SNS), entangled initial probes can achieve the (optimal) Heisenberg Scaling (HS) $O(N^{-1})$~\cite{Giovannetti2004}. 
Beyond representing the optimal scaling of estimation precision with $N$, HS also provides a witness of multipartite entanglement~\cite{hyllus_2012, toth_2012}.

When the parallel strategy involves unitary channels $\Lambda_\theta$, HS can always be achieved~\cite{quantum_metrology_giovannetti}, while a richer phenomenology emerges in the presence of noise~\cite{Kolodyski_2013}. For example, unitary encoding can still deliver HS in the presence of transversal noise~\cite{AcinPRL2013} or photon losses in two-mode interferometry~\cite{qpe_lossy_interferometers}. In contrast, for full-rank channels, only SNS can be reached~\cite{Fujiwara2008}. Under suitable conditions, HS can be recovered via quantum error correction, even when noise appears to irreversibly compromise the parameter encoding~\cite{Zhou2018}. Conditions were established to determine when a parameter-independent noisy channel following the encoding transformation degrades the estimation precision~\cite{Lu2015}. Lower bounds on the precision have been proposed~\cite{Alipour2014, peng_dissipative_qfi_pra_2024}.
Finally, encoding strategies beyond the parallel one are studied in~\cite{albarelli2025, mehmood2026}. By exploiting the more general framework of quantum combs, the strategy in \cite{albarelli2025} can be more effective, albeit at the cost of a greater complexity.

In this paper, we address the question of under what conditions $N$ uncorrelated, parallel copies of single-qubit open encoding channels can achieve HS. Here we consider a very general scenario in which the encoding channel cannot be decomposed into a sequence of a unitary transformations followed by noise. Moreover, in our setting the parameter is not only encoded via the probes' effective Hamiltonian of a Gorini-Kossakowski-Sudarshan-Lindblad master equation. In Ref.~\cite{Ji2008}, an open channel that outperforms SNS is presented. However, the question of whether an open channel with the features above can achieve HS is left open.

With our paper we answer affirmatively to this relevant problem. Specifically, we identify a class of rank-2 random unitary channels that achieves HS under a parallel strategy operating on a maximally entangled input state. The corresponding output state also exhibits genuine multipartite entanglement and enables estimation precision that saturates the upper bound derived via the channel extension technique~\cite{Fujiwara2008, Kolodyski_2013}, both asymptotically and for finite $N$.
The class of rank-2 random unitary channels achieving HS has a clear quantum circuit implementation, which could be easily employed to test the applicability of the discussed non-unitary encoding in a quantum-simulation. Our finding demonstrates optimal estimation precision with non-unitary encoding, without the need for any auxiliary system. We also identify the specific cases in which HS can be achieved using local measurement operators, as in Ref.~\cite{quantum_metrology_giovannetti}. 

\paragraph{Precision of quantum parameter estimation.---} Consider an ensemble of $N$-qubit probes prepared in an input state $\rhoin \in S(\mathcal{H}^{\otimes N})$, with no prior dependence on the parameter.
Let $\Lambda_\theta$ be a $\theta$-dependent quantum channel, i.e., a completely positive trace-preserving (CPTP) map acting on the space $S(\mathcal{H})$ of the density operators, where $\mathcal{H}$ is a $d$-dimensional Hilbert space. The action of $\Lambda_\theta$ on $\hat{\rho} \in S(\mathcal{H})$ is represented using a set of $\theta$-dependent Kraus operators $\mathcal{K} = \{ \hat{K}_a  \: | \: \sum_a \hat{K}_a^\dagger \hat{K}_a = \hat{\id} \}_{a=0}^{r-1}$, where $r \leq d^2$ is the \textit{channel rank}: $\hat{\rho} \mapsto \hat\rho_{\theta} := \Lambda_\theta [\hat{\rho}] = \sum_{a=0}^{r-1} \hat{K}_a \hat{\rho} \hat{K}_a^\dagger$~\cite{Kraus_1983, Nielsen2012}. 
One or more copies of the channel $\Lambda_\theta$ are applied to $\rhoin$ or its subsystems, encoding the parameter $\theta$ into the output state $\rhoout$ of the probing system. Finally, a quantum measurement described by Positive Operator-Valued Measures (POVMs) $\{\hat{M}_x\}$ is performed on the output state, yielding outcomes $\{m_x\}$ from which $\theta$ is estimated through an appropriate estimator $\Theta(\{m_x\})$.

For unbiased estimators, the quantum Cramér–Rao bound (QCRB)~\cite{Helstrom1967} sets a lower bound on the estimation uncertainty: $\Delta \Theta \geq 1/\sqrt{\mathcal{F}_Q[\rhoout]}$, where $\Delta \Theta$ is the standard deviation of $\Theta$ and $\mathcal{F}_Q[\rhoout]$ is the Quantum Fisher Information (QFI) of $\rhoout$. The QFI quantifies the maximum amount of information about $\theta$ that can be extracted from $\rhoout$, and is defined as $\mathcal{F}_Q (\rhoout) = \tr (\rhoout \sld^2)$, where $\sld$ is the Symmetric Logarithmic Derivative (SLD)~\cite{Helstrom1967}.
From the QCRB, a larger QFI allows for greater estimation precision. The QCRB can be saturated, under appropriate conditions, by measuring $\rhoout$ with an optimal POVM~\cite{braunstein_prl_1994}. Once the encoding channel is set, the estimate precision can be improved only by carefully selecting the protocol's input state.

In this paper, $\theta$ is encoded in the state of $N$ qubits through the parallel application of $N$ uncorrelated copies of the channel $\Lambda_\theta$. An optimization over the space of input states $S(\mathcal{H}^{\otimes N})$ defines the so-called \textit{channel QFI}~\cite{Fujiwara2008}:
\begin{equation}
\mathcal{F}_Q \left[ \Lambda_\theta^{\otimes N} \right] = \max_{\rhoin \in S(\mathcal{H}^{\otimes N})} \mathcal{F}_Q \left[ \Lambda_\theta^{\otimes N}(\rhoin)\right].
\label{eq:channel_qfi}
\end{equation}
When the optimization is restricted to separable input states, the resulting precision bound is the Standard Quantum Limit (SQL), which exhibits SNS.

A saturable upper bound on the channel QFI can be obtained by extending the input Hilbert space $\mathcal{H}^{\otimes N}$ with an auxiliary system whose Hilbert space $\mathcal{H}_A^{\otimes N}$ has the same dimension~\cite{Fujiwara2008}.
This strategy employs a possibly entangled extended input state $\rhoin^{\rm ext} \in S(\mathcal{H}^{\otimes N} \otimes \mathcal{H}_A^{\otimes N})$. The parameter is encoded by applying $\Lambda_\theta$ to each qubit while leaving the auxiliary system untouched.
The QFI of the resulting state, $\mathcal{F}_Q \left[(\Lambda_\theta \otimes \id)^{\otimes N} \rhoin^{\rm ext} \right] $, is the \textit{extended QFI}~\cite{quantum_channel_identification_problem, Fujiwara2008, Kolodyski_2013}. Maximizing this quantity over $\rhoin^{\rm ext}$ yields the \textit{extended channel QFI} $\mathcal{F}_Q^{\: \rm ext} [\Lambda_\theta^{\otimes N}] := \mathcal{F}_Q \left[(\Lambda_\theta \otimes \id)^{\otimes N} \right]$, where $\mathcal{F}_Q^{\: \rm ext} [\Lambda_\theta^{\otimes N}] \geq \mathcal{F}_Q [\Lambda_\theta^{\otimes N}]$ with the equality holding for an optimal pure $\rhoin^{\rm ext}$.

The extended channel QFI is evaluated as~\cite{Fujiwara2008, DemkowiczDobrzaski2012, Escher2011, prl_kurdzialek_2024}
\begin{equation}
    \ExtQfiLambda = 4 \min_{\tilde{\mathcal{K}}} \left[ N \norm{\hat{A}_{\tilde{\mathcal{K}}}} + N(N-1) \norm{\hat{B}_{\tilde{\mathcal{K}}}}^2 \right],
    \label{eq:extended_channel_qfi}
\end{equation}
which is computationally more convenient than Eq.~\eqref{eq:channel_qfi}, involving only single-qubit Kraus operators and not requiring input state optimization. 
The minimization in Eq.~\eqref{eq:extended_channel_qfi} is performed over all equivalent Kraus representations $\tilde{\mathcal{K}} = \{ \hat{K}_a' = \sum_b V_{a b} \hat{K}_b \}_{a=0}^{r-1}$, where $\hat V$ is a $\theta$-dependent unitary $r \times r$ operator~\footnote{The optimization over equivalent Kraus representations is required because the QFI of a mixed state is obtained by minimizing the QFI over all its purifications, where the different purifications correspond to the gauge freedom in the Kraus representation~\cite{Escher2011, Stinespring1955}.}. 
Here, $\norm{\cdot}$ is the operator norm, $\hat{A}_{\tilde{\mathcal{K}}} = \sum_a (\partial_\theta \hat{K}_a')^\dagger \partial_\theta \hat{K}_a'$ and $\hat{B}_{\tilde{\mathcal{K}}} = i\sum_a (\partial_\theta \hat{K}_a')^\dagger \hat{K}_a'$ are $d$-dimensional Hermitian operators. 

\paragraph{HS of channel QFI with non-unitary encoding.---} The condition $\| \hat{B}_{\tilde{\mathcal{K}}} \| \neq 0$ in Eq.~\eqref{eq:extended_channel_qfi} for all equivalent Kraus representations $\tilde{\mathcal{K}}$ is \emph{necessary and sufficient} for $\mathcal{F}_Q^{\: \rm ext} [\Lambda_\theta^{\otimes N}]$ to exhibit the HS. For the channel QFI, however, it is \textit{only necessary}, as Eq.~\eqref{eq:extended_channel_qfi} is a not-always saturable upper bound for Eq.~\eqref{eq:channel_qfi}. The condition $\| \hat{B}_{\tilde{\mathcal{K}}} \| \neq 0$ holds for all equivalent Kraus representations if and only if there is no $r \times r$ Hermitian operator $\hat h$ satisfying~\cite{DemkowiczDobrzaski2012} 
\begin{equation}
    \sum_{a,b=1}^{r} h_{a b} \hat{K}_a^\dagger \hat{K}_b = \hat{B}_{\mathcal{K}}.
    \label{eq:necessary_condition_hs}
\end{equation}

When employing uncorrelated unitary encoding channels ($r=1$), Eq.~\eqref{eq:necessary_condition_hs} is never fulfilled and the HS of the channel QFI can be achieved. Conversely, for full-rank channels ($r=d^2$), even the extended channel QFI exhibits the SNS, being Eq.~\eqref{eq:necessary_condition_hs} always satisfied~\cite{Fujiwara2008}. Hence, among open channels acting on qubits, only rank-2 and rank-3 channels might achieve HS. However, no \emph{sufficient condition} has yet been established to determine whether they can attain the HS of Eq.~\eqref{eq:channel_qfi}.

To partially address this issue, we consider the single-qubit rank-2 channel $\Lambda_\theta$ described by Kraus operators
\begin{equation}
    \hat{K}_0 = \sqrt{p} \, \hat{U}_\alpha [\phi_0(\theta)],
    \quad
    \hat{K}_1 = \sqrt{1-p} \, \hat{\sigma}_\beta \hat{U}_\alpha [\phi_1(\theta)],
    \label{eq:sq_channel}
\end{equation}
where $U_\alpha[\phi] = \exp(i \phi \hat{\sigma}_\alpha/2)$;  $\hat{\sigma}_{\alpha}, \hat{\sigma}_{\beta} \in \{\hat{\sigma}_x, \hat{\sigma}_y, \hat{\sigma}_z \}$ are Pauli matrices; $\phi_{0}, \phi_{1}$ are the (known, real) encoding functions that contains information about $\theta$; and $p \in (0,1)$~\footnote{For $p=0$ ($p=1$), the channel rank reduces to $r=1$, and the encoding is implemented solely by the unitary operator $\hat{U}_\alpha [\phi_0]$ ($\hat{U}_\alpha [\phi_1]$).}. The map in Eq.~\eqref{eq:sq_channel} is a random-unitary channel~\cite{Audenaert2008}, as $\hat{U}_\alpha$ and $\hat{\sigma}_\beta \hat{U}_\alpha$ are unitary operators. Nevertheless, the parameter is encoded non-unitarily through the classical mixing of the two Kraus branches with weights $p$ and $1-p$. 
The rank-2 random unitary channel of Eq.~\eqref{eq:sq_channel} can be implemented experimentally by the quantum circuit shown in Fig.~\ref{fig:circuit_simulation}. The circuit realizes a dilation of the open channel using an auxiliary qubit and two controlled-unitary gates, each conditioned on the auxiliary qubit's state. Discarding the measurement outcomes of the auxiliary qubit (x-mark in the figure) yields the random unitary channel of Eq.~\eqref{eq:sq_channel}. This circuit has striking similarities with the scheme experimentally implemented in Ref.~\cite{ChatterjeePRL2025}, which differs from ours just in the postselection (instead, of discarding) of the measurement outcomes. The postselection operated in \cite{ChatterjeePRL2025} allows to realize superpositions of the two unitaries under scrutiny. Thus, with a minor change of the experimental platform in Ref.~\cite{ChatterjeePRL2025}---spin-1/2 nuclei of the DBFM molecule in a nuclear magnetic resonance context---we may also implement the rank-2 random unitary channel of Eq.~\eqref{eq:sq_channel}.

Unless specified, we consider $\hat{\sigma}_\beta \neq \hat{\sigma}_\alpha$; the case $\hat{\sigma}_\beta = \hat{\sigma}_\alpha$ is discussed in the Appendix. It can be shown~\cite{supplementary_material} that no Hermitian matrix $h$ satisfying Eq.~\eqref{eq:necessary_condition_hs} exists for the channel in Eq.~\eqref{eq:sq_channel}, unless $p\partial_\theta \phi_0  = -(1-p)\partial_\theta \phi_1$.
Hence, except this single case, the extended channel QFI exhibits HS, and can be evaluated as
\begin{equation}
    \ExtQfiLambda = C_1 N^2 +  C_2 N,
    \label{eq:extended_channel_qfi_my_channel_alpha_neq_beta}
\end{equation}
where $C_1 := [p \, \partial_\theta\phi_0 + (1-p) \partial_\theta\phi_1]^2$ and $C_2 := p (1-p) \left( \partial_\theta \phi_- \right)^2$, with $\phi_\pm := \phi_0 \pm \phi_1$. We now prove that also the channel QFI of $\Lambda_\theta$ implemented by the operators in Eq.~\eqref{eq:sq_channel} can exhibit HS.

The HS of the channel QFI is established by identifying an input state that leads to a QFI that scales quadratically with $N$. Since the optimal state of Eq.~\eqref{eq:channel_qfi} is pure for any $\Lambda_{\theta}$~\footnote{This follows from the convexity of the QFI and its monotonicity under CPTP maps~\cite{Petz1996}. See~\cite{quantum_channel_identification_problem}.}, we select a pure input state. We also require that the input state maximizes
the variance of the Hamiltonian entering the unitary $U_\alpha^{\otimes N}$ in Eq.~\eqref{eq:sq_channel}. This choice is motivated by analogy with the unitary case~\cite{quantum_metrology_giovannetti}, in which such a pure input state achieves the optimal metrological performance; although the encoding considered in this paper is not unitary, the parameter dependence appears in the phases of the Kraus operators.
Hence, denoting by $\ket{\pm_\alpha}$ the eigenstates of $\hat{\sigma}_\alpha$ with eigenvalues $\pm 1$, the pure input state we seek is the (maximally entangled) GHZ state in the $\hat{\sigma}_\alpha^{\otimes N}$ basis:
\begin{equation}
    \ket{\psi_\text{in}} = \frac{\ket{+_\alpha}^{\otimes N} +\ket{-_\alpha}^{\otimes N}}{\sqrt{2}},
    \label{eq:input_state}
\end{equation}
namely the superposition of the eigenvectors associated with the maximum and minimum eigenvalues of $\hat{\sigma}_\alpha^{\otimes N}$.

Let us now discuss how the operators in Eq.~\eqref{eq:sq_channel} encodes $\theta$ into the input state of Eq.~\eqref{eq:input_state}. The parallel channels application is described by the $N$-qubit Kraus operators $\mathcal{K}_N = \{\hat{K}_a^{(N)} := \bigotimes_{j = 1}^N \hat{K}_{a_j} \}_{a = 0}^{2^N -1}$. Each digit $a_j\in\{0,1\}$ of the binary representation of $a$ specifies whether $\hat{K}_0$ or $\hat{K}_1$ acts on the $j$-th qubit. Each operator $\hat{K}_a^{(N)}$ maps $\ket{+_\alpha}^{\otimes N} (\ket{-_\alpha}^{\otimes N})$ onto a state proportional to the product state $\ket{a} = \bigotimes_j \ket{a_j}$ ($\ket{\bar{a}} = \bigotimes_j \ket{\bar{a}_j}$, with the bar denoting the bitwise negation), whose $j$-th qubit is in $\ket{+_\alpha}$ if $a_j=0$ and in $\ket{-_\alpha}$ if $a_j=1$. Therefore, the output state in Eq.~\eqref{eq:input_state} evolves into
\begin{equation}
\rhoout = 
\sum_{a = 0}^{2^N -1} \frac{\omega_{\abs{a}}}{2}
\bigg[ \ketbra{a}{a} + \ketbra{\bar{a}}{\bar{a}}  
\label{eq:output_state}
+ g^{\: \abs{a}} e^{i \varphi_{\abs{a}}} \ketbra{a}{\bar{a}}
+ \text{h.c.} \bigg],
\end{equation}
which is a mixed state with full support in $\mathcal{H}^{\otimes N}$.
In Eq.~\eqref{eq:output_state}, $\abs{a}$ denotes the Hamming weight~\cite{Hamming1950} of the binary representation of $a$, $\varphi_{\abs{a}} := (N - \abs{a}) \phi_0 + \abs{a} \phi_1$ are the accumulated $\theta$-dependent phases, and $\omega_{\abs{a}} :=  p^{N - \abs{a}} (1-p)^{\abs{a}}$ are the coefficients of a binomial distribution with probability $p$ being the one in Eq.~\eqref{eq:sq_channel}. Moreover, $g=\pm 1$ is determined by the action of $\hat{\sigma}_\beta$ on $\ket{\pm_\alpha}$. Despite obtained by applying an open channel in parallel, $\rhoout$ exhibits genuine multipartite entanglement. 
This is demonstrated (see Appendix) using the entanglement witness based on the Schmidt decomposition in operator space~\cite{Zhang2024}.

\begin{figure}
    \centering
    \includegraphics[width=0.975\columnwidth]{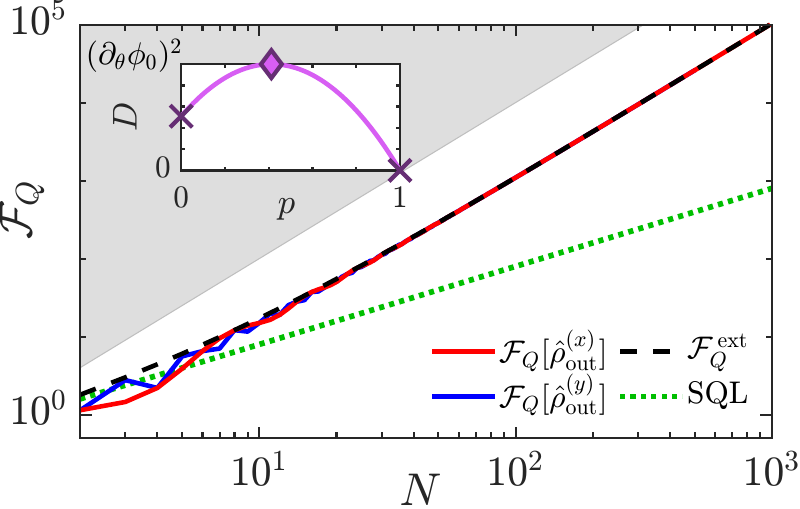}
    \caption{
    Scaling of the QFI with $N$. The encoding parameters are fixed to $p = 0.6$, $\phi_0 = \theta$, $\phi_1 = -0.7\theta + 0.5$ and $\hat{\sigma}_\alpha = \hat{\sigma}_z$. The QFI for the non-unitary encoding of Eq.~\eqref{eq:exact_qfi}, exhibiting HS, is plotted for $\hat{\sigma}_\beta = \hat{\sigma}_x$ (solid blue curve) and $\hat{\sigma}_\beta = \hat{\sigma}_y$ (solid red curve). The extended channel QFI of Eq.~\eqref{eq:extended_channel_qfi_my_channel_alpha_neq_beta} (black dashed curve) and the SQL (green dotted line) are also shown. 
    The gray region highlights QFI values that exceed those achievable by selecting the unitary encoding $\hat{U}_z[\theta]$, corresponding to the optimal choice $p=1$ in Eq.~\eqref{eq:sq_channel}. \textit{Inset}: Plot of $D = (\partial_{\theta}\phi_0)^2 - C_1$ as a function of $p$.
    }
    \label{fig:qfi}
\end{figure}

The main results of this paper is the analytical derivation of $\mathcal{F}_Q[\rhoout]$ for the channel in Eq.~\eqref{eq:sq_channel} attaining HS:
\begin{equation}
    \mathcal{F}_Q [\rhoout]  =  \ExtQfiLambda - (\partial_\theta\phi_-)^2 f(\phi_+)S,
    \label{eq:exact_qfi}
\end{equation}
where $f(\phi) := (1 - g^N \cos(N \phi))/2$ and $S\geq 0$ is given by
\begin{equation}
  S := \frac{p^N (1-p)^N}{2}\sum_{n=0}^{N} \binom{N}{n}\frac{(N - 2n)^2}{\omega_n + \omega_{N-n}} \leq \frac{N R^N}{4}
  \label{eq:S}
\end{equation}
with $R := 2 \sqrt{p(1-p)} \leq 1$ (see also Appendix for details). Note that for certain values of $g$ and $\phi_+$, the function $f(\phi_+)$ can give rise to an even-odd oscillation of the QFI with $N$. This behavior has been only partially described in the literature in the special case $(\hat{\sigma}_\alpha = \hat{\sigma}_z, \: \hat{\sigma}_\beta = \hat{\sigma}_y, \: \phi_1 = \phi_0)$~\cite{Falaye2017}. 
In the large-$N$ limit, $S$ vanishes unless for $p=1/2$, in which case $S= N/4$. Moreover, since $\partial_\theta\phi_-$ does not depend on $N$, $f(\phi)\in[0,1]$ and $S\leq N/4$, the difference $\mathcal{F}_Q^{\: \rm ext} [\Lambda_\theta^{\otimes N}] - \mathcal{F}_Q [\rhoout] = (\partial_\theta\phi_-)^2 f(\phi_+)S$ in Eq.~\eqref{eq:exact_qfi} grows at most linearly with $N$. As a result, $\mathcal{F}_Q[\rhoout]$ exhibits HS for every $N$, like $\mathcal{F}_Q^{\: \rm ext} [\Lambda_\theta^{\otimes N}]$. Asymptotically, whenever $C_1 \neq 0$, one finds
\begin{equation}
    \mathcal{F}_Q[\rhoout] \sim \mathcal{F}_Q \left[\Lambda_\theta^{\otimes N}\right] \sim \ExtQfiLambda \sim C_1 N^2.
    \label{eq:QFI_asymptotics}
\end{equation}

Fig.~\ref{fig:qfi} compares the QFI achieved by the different strategies discussed in this paper. 
The gray region highlights the QFI values that exceed those attained by the best-performing unitary encoding among $\hat{U}_\alpha [\phi_0(\theta)]$ and $\hat{\sigma}_\beta \hat{U}_\alpha [\phi_1(\theta)]$. This represents an upper bound on $\mathcal{F}_Q [\rhoout]$~\cite{Giovannetti2011}. 
The black dashed curve is the corresponding extended channel QFI of Eq.~\eqref{eq:extended_channel_qfi_my_channel_alpha_neq_beta}, which is a tighter upper bound of $\mathcal{F}_Q [\rhoout]$ w.r.t.~the boundary of the gray region. The solid blue and red curves show the QFI of Eq.~\eqref{eq:exact_qfi} for the non-unitary encoding with two different choices of $\hat{\sigma}_\beta$. Notably, they both exhibit HS, with the red curve displaying the even-odd oscillations discussed before. Moreover, they both saturate the $O(N^2)$-behavior of the extended channel QFI and far exceed the SQL for large $N$. In the inset of Fig.~\ref{fig:qfi} we plot the difference $D := \max\{(\partial_{\theta}\phi_0)^2, (\partial_\theta \phi_1)^2\} - C_1$~\footnote{Note that $\abs{p \, \partial_\theta\phi_0 + (1-p) \partial_\theta\phi_1} \leq \max \left( \abs{\partial_\theta \phi_0}, \abs{\partial_\theta \phi_1} \right)$ implies $D \geq 0$ for every $p$, $\phi_0$ and $\phi_1$.} between the coefficients of the $O(N^2)$ term of the QFI for the best-performing unitary encoding and the non-unitary one in Eq.~\eqref{eq:sq_channel}. It represents the divergence from saturating the boundary of the gray region. Extremal values of $p=0,1$ (dark purple crosses) turn the non-unitary into a unitary encoding, whereas the value of $p$ such that $p\partial_\theta \phi_0  = -(1-p)\partial_\theta \phi_1$ (purple diamond) entails SNS. 

\begin{figure}[t]
\centering
\includegraphics[width=0.9\linewidth]{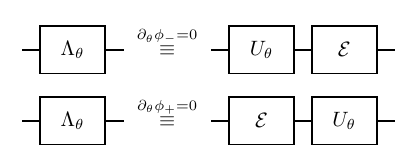}
\caption{Decomposition of the channel in Eq.~\eqref{eq:sq_channel} into a unitary encoding channel $U_\theta$ and a parameter-independent noise channel $\mathcal{E}$, for $\partial_\theta \phi_\pm=0$.}
\label{fig:encoding_noise_decomposition}
\end{figure}

\paragraph{Special cases: encoding-noise decomposition.---} The condition $\partial_\theta \phi_\pm = 0$ is associated to direct physical interpretations~\cite{supplementary_material}, depicted in Fig.~\ref{fig:encoding_noise_decomposition}. That is, the channel in Eq.~\eqref{eq:sq_channel} admits a decomposition into a unitary channel with generator $\hat{\sigma}_\alpha$, implementing the parameter encoding, and a $\theta$-independent noise channel, applied either before ($\partial_\theta \phi_+ = 0$) or after ($\partial \phi_- = 0$) the encoding.  

In the case with $\partial_\theta \phi_+ = 0$, HS holds unless $p = 1/2$. The case with $\partial_{\theta}\phi_- = 0$ can be addressed using the methodologies introduced in Ref.~\cite{Lu2015}. In particular, the operators of the noise channel $\mathcal{E}$ after the unitary encoding satisfy the conditions of the a theorem of Ref.~\cite{Lu2015}, whereby the QFI is not altered by the noise. In fact, when $\phi_1 = \phi_0$ up to a constant, the HS of the $\mathcal{F}_Q[\rhoout]$ is achieved for any $N, p$ since $C_1 = (\partial_\theta \phi_0)^2$ and $C_2 = 0$. Moreover, whenever $\partial_\theta \phi_- = 0$, Eqs.~\eqref{eq:extended_channel_qfi_my_channel_alpha_neq_beta} and \eqref{eq:exact_qfi} coincide, meaning that the input state in Eq.~\eqref{eq:input_state} saturates Eq.~\eqref{eq:extended_channel_qfi_my_channel_alpha_neq_beta}. Finally, when $\phi_{-} = \arccos(g) + 2 k \pi$ ($k \in \mathbb{Z}$), we also determine that the Fisher information obtained by locally measuring each qubit independently also exhibits the HS. This enforces that the noise channel applied after the encoding can also preserve the optimality of local measurements strategy~\cite{Lu2015}.     

\paragraph{Discussion.---} The investigation of estimation precision scaling for open quantum systems is particularly relevant as there are many situations in which parameter encoding is inherently non-unitary. Quantum-enhanced metrology of noisy parameters can be also fundamental to develop efficient protocols for error mitigation~\cite{Cai2023} and partial error correction/fault tolerance~\cite{beny2010, Xu2023, Akahoshi2024, Berthusen2024, Dutta2025, Gerhard2026}, as well as to design reliable lossy communication channels~\cite{Herbst2015, Liao2017}. Furthermore, parallel estimation protocols can be experimentally more efficient than other strategies~\cite{Collins2015, DePasquale2017, pirandola_2017, Demkowicz2017, Salek2022, Kurd2023, albarelli2025}, since they only require a single encoding layer and no mid-circuit measurements or feedback operations.

In such a context, our results provide a class of non-unitary encoding channels---rank-2 random unitary channels described by Eq.~\eqref{eq:sq_channel}---that exhibit quantum metrological advantage. In general, these channels cannot be decomposed into a sequence of unitary and open channel encoding and, more importantly, exhibits HS at finite $N$. This fact has practical implications for quantum computing: if a quantum unitary gate corrupted by noise takes the form of a rank-2 random unitary channel belonging to the class determined in this paper, then such noise source do not need to be corrected or mitigated. This is because the final state produced by the non-unitary encoding remains a genuine multipartite entangled state.

For an experimental realization of non-unitary encoding with HS, a first step could consist in determining a microscopic representation of random unitary channels, through the design of an engineered environment coupling with the probes. As further outlook, one could extend our results to an ensemble of probes with dimension greater than two, and study whether analogue conditions can exhibit HS when estimating a noise parameter in a generic disordered quantum system~\cite{KropfPRX2016}, where the QFI is obtained by averaging over single unitary dynamical realizations of the system. 

\begin{acknowledgments}
{\it Acknowledgements.---} This work has been financial supported by the European project ``High Performance Computer and Quantum Simulator hybrid (HPCQS)'' with grant agreement No. 101018180 funded by the European Union's Horizon 2020 research and innovation programme.
\end{acknowledgments}

\bibliography{bibliography_arxiv}

\begin{center}
    {\Large\textbf{Appendix}} 
\end{center}

\paragraph{Alternative form of the HS criterion.--}  
The necessary condition for the QFI to attain the HS in Eq.~\eqref{eq:necessary_condition_hs} can be reformulated in a more operational form. Calling $\Gamma_{\mathcal{K}} : \Her (\mathcal{M}_{r} (\mathbb{C}))  \to  \Her (\mathcal{M}_{d} (\mathbb{C}))$ the linear transformation $\hat{h} \mapsto \sum_{a,b=0}^{r-1} h_{ab} \hat{K}_a^\dagger \hat{K}_b$, with $\Her (\mathcal{M}_{\ell} (\mathbb{C}))$ being the vector space of the Hermitian $\ell \times \ell$ operators, the channel QFI of Eq.~\eqref{eq:channel_qfi} can grow as $O(N^2)$ only if
\begin{equation}
    B_\mathcal{K} \notin \im (\Gamma_\mathcal{K}),
    \label{eq:necessary_condition_hs_hnks}
\end{equation}
where $\im (\Gamma_\mathcal{K})$ denotes the image of $\Gamma_\mathcal{K}$. Expressed in an equivalent form, condition of Eq.~\eqref{eq:necessary_condition_hs_hnks} has been denoted as \myquote{Hamiltonian-not-in-Kraus-span} condition~\cite{ZhouPRXQuantum2021}. In particular, for rank-2 quantum channels, $\im (\Gamma_\mathcal{K}) = \Span_\mathbb{R} \{ \id_{d},  \hat{K}_1^\dagger \hat{K}_0 + \hat{K}_0^\dagger \hat{K}_1, i(\hat{K}_1^\dagger \hat{K}_0 - \hat{K}_0^\dagger \hat{K}_1), \hat{K}_0^\dagger \hat{K}_0 - \hat{K}_1^\dagger \hat{K}_1 \}$.
If $\Gamma_\mathcal{K}$ is surjective, then the HS cannot be achieved. This is the case for full-rank quantum channels, which have $\im (\Gamma_\mathcal{K}) = \Her (\mathcal{M}_{d} (\mathbb{C}))$~\cite{Fujiwara2008}. Conversely, when $d > r$ (e.g., rank-2 channels acting on qutrits), we have $\dim[\im\left(\Gamma_\mathcal{K}\right)]< d^2=\dim[\Her\left(\mathcal{M}_{d}(\mathbb{C})\right)]$. Hence, Eq.~\eqref{eq:necessary_condition_hs_hnks} can be satisfied if $\Gamma_\mathcal{K}$ is injective. 
This is the case for unitary operators, for which $\im(\Gamma_\mathcal{K}) = \Span_\mathbb{R}(\id)$.

The channel of Eq.~\eqref{eq:sq_channel} has $d=r$; thus, achieving HS is possible because $\ker(\Gamma_\mathcal{K}) \neq \{0\}$ for $\alpha \neq \beta$, with $\ker(\Gamma_\mathcal{K})$ being the kernel of $\Gamma_{\mathcal{K}}$, which implies that $\Gamma_\mathcal{K}$ is neither injective nor surjective. Specifically, ${\rm Im} (\Gamma_\mathcal{K}) = \Span_\mathbb{R} \{ \id, \Re(\hat{T}), \Im(\hat{T}) \}$ with $\Re$, $\Im$ denoting the real and imaginary parts respectively, where $\hat{T} := \exp\left(- i \phi_0 \hat\sigma_\alpha/2\right) \hat\sigma_\beta \exp\left( i \phi_1 \hat\sigma_\alpha/2\right)$ is a linear combination of $\hat{\sigma}_\beta, \hat{\sigma}_\gamma$, with $\alpha, \beta, \gamma \in \{x,y,z\}$ all different from each other. Since $\hat B_\mathcal{K} \propto \hat{\sigma}_\alpha$, $B_\mathcal{K} \notin{\rm Im}(\Gamma_\mathcal{K})$, i.e., Eq.~\eqref{eq:necessary_condition_hs_hnks} is satisfied~\cite{supplementary_material}.

\paragraph{QFI for non-unitary encoding.--}
Here, we outline the derivation of Eq.~\eqref{eq:exact_qfi}. First, we rewrite the output state in Eq.~\eqref{eq:output_state} as
$\rhoout = \sum_a \omega_{\abs{a}} \hat{\rho}_a$, where $\hat{\rho}_a = |\psi_a\rangle\!\langle\psi_a|$ is the projector onto the state $\ket{\psi_a} :=
(\ket{a} + g e^{i\varphi_{\abs{a}}}\ket{\bar{a}})/\sqrt{2}$.
Then, due to the convexity of QFI, one has that 
\begin{equation}
\mathcal{F}_Q \left[\sum_a \omega_{\abs{a}} \hat{\rho}_a \right] \le 
\sum_a \omega_{\abs{a}}\,\mathcal{F}_Q[\hat{\rho}_a] := \widetilde{\mathcal{F}}_Q \left[ \rhoout \right],
\label{eq:qfi_convexity}
\end{equation}
where $\mathcal{F}_Q ( \hat{\rho}_a) {=} 4  \left[ \braket{\partial_\theta \psi_a | \partial_\theta \psi_a} - \abs{\braket{\partial_\theta \psi_a | \psi_a}}^2 \right] {=} (\partial_\theta \varphi_{\abs{a}})^2$ with $\hat{\rho}_a$ a pure state~\cite{braunstein_prl_1994}. 
Since $\mathcal{F}_Q(\hat{\rho}_a)$ and $\omega_{\abs{a}}$ depend only on $\abs{a} = n \in \{0, \dots, N \}$, we obtain:
\begin{equation}
\widetilde{\mathcal{F}}_Q [\rhoout] 
=\sum_{n =0}^N \binom{N}{n} \omega_n \left(\partial_\theta \varphi_n\right)^2 = \ExtQfiLambda.
\label{eq:upper_bounds_coicide}
\end{equation}
Hence, $\widetilde{\mathcal{F}}_Q ( \rhoout)$ is an upper bound of $\mathcal{F}_Q(\rhoout)$, which coincides with the extended channel QFI. Since the states $\{ \hat{\rho}_a\}$ are not all supported on
orthogonal subspaces, as $\braket{\psi_a| \psi_b} = \delta_{a,b} + g \, \delta_{\bar{a}, b} \left(e^{i\varphi_{\abs{a}}} + e^{- i \varphi_{N - \abs{a}}} \right)/2$, the overlap between $\ket{\psi_a}$ and $\ket{\psi_{\bar{a}}}$ affects $\mathcal{F}_Q(\rhoout)$. However, as proven by Eq.~\eqref{eq:upper_bounds_coicide}, this effect can be avoided by the introduction of an auxiliary system.

To calculate the exact value of $\mathcal{F}_Q(\rhoout)$, we express the output state as a (weighted) direct sum of density operators with supports $\mathcal{H}_a = \Span_\mathbb{C}\{ \ket{a}, \ket{\bar{a}} \}$ that decompose the Hilbert space $\mathcal{H}^{\otimes N}$, namely
$\rhoout = \bigoplus_{a =0}^{2^{N-1}-1} \Omega_{\abs{a}} \hat{\xi}_a$, where $\Omega_{\abs{a}} := \omega_{\abs{a}} + \omega_{N-\abs{a}}$, and each normalized state
$\hat{\xi}_a := (\omega_{\abs{a}} \hat{\rho}_a + \omega_{N-\abs{a}} \hat{\rho}_{\bar{a}})/\Omega_{\abs{a}}$ is only supported on $\mathcal{H}_a$.
This induces a $2 \times 2$ block-diagonal structure of the SLD, so that the total QFI $\mathcal{F}_Q(\rhoout)$ is given by the weighted sum of the QFIs $\mathcal{F}_Q(\hat{\xi}_a)$ associated with the individual mixed operators $\{\hat{\xi}_a\}_a$. The latter can be diagonalized as  $\hat{\xi}_a = \sum_{k=\pm} \mu_k^{(a)} \ketbra{\mu_k^{(a)}}{\mu_k^{(a)}}$, where
\begin{equation}
    \mu_\pm^{(a)} = \frac{1}{2}\left( 1 \pm \big|\widetilde{\omega}_{\, \abs{a}}\big| \right),
    \qquad
    \ket{\mu_\pm^{(a)}} = \frac{e^{i \text{arg}(\widetilde{\omega}_{\, \abs{a}})} \ket{a} \pm \ket{\bar{a}}}{\sqrt{2}}, 
\end{equation}
where $\widetilde{\omega}_{\, \abs{a}} = (\omega_{\abs{a}} e^{i \varphi_{\abs{a}}} + \omega_{N - \abs{a}} e^{- i \varphi_{N-\abs{a}}})/\Omega_{\abs{a}} \in \mathbb{C}$.
The spectral decomposition of $\rhoout$ allows to directly compute the individual QFIs $\mathcal{F}_Q(\hat{\xi}_a)$~\cite{paris2009}, as well as the QFI $\mathcal{F}_Q(\rhoout)$. The detailed derivation of \eqref{eq:exact_qfi} is in the Supplemental Material~\cite{supplementary_material}.

The discrepancy between $\mathcal{F}_Q^{\: \rm ext}[\rhoout]$ and $\mathcal{F}_Q[\rhoout]$ disappears when either $f(\phi_+)$ or $\partial_\theta\phi_-$ vanishes. First note that
the overlap between complementary states, $|\psi_{a}\rangle$ and $|\psi_{\bar a}\rangle$, is independent of $a$ and satisfies $2\left|\langle\psi_a|\psi_{\bar a}\rangle\right|^2 = 1+\cos(N\phi_+)$.
Consequently, the function $f(\phi_+) = (1 - g^N \cos(N \phi_+))/2$, defined below Eq.~\eqref{eq:exact_qfi}, can be expressed solely in terms of $\left|\langle\psi_a|\psi_{\bar a}\rangle\right|^2$ and $g^N$.
It can be verified~\cite{supplementary_material} that $f(\phi_+)$ vanishes if and only if 
$\ket{\psi_a}$ and $\ket{\psi_{\bar{a}}}$ are orthogonal for $g^N=-1$, or parallel for $g^N=+1$. These conditions can be enforced through a suitable choice of $\phi_+$ ($k\in\mathbb Z$):
\begin{align}
    \abs{\braket{\psi_a | \psi_{\bar{a}}}}^2 &= 0 
    \: \iff \: \phi_+= (2k+1)\pi/N,  \\
    \abs{\braket{\psi_a | \psi_{\bar{a}}}}^2 &= 1 
    \: \iff \: \phi_+= 2k\pi/N. 
\end{align}

Conversely, when $\partial_\theta\phi_-=0$ (the other condition such that $\mathcal{F}_Q[\rhoout]=\mathcal{F}_Q^{\: \rm ext}[\rhoout]$), the total encoding can be decomposed into a unitary encoding step followed by a noisy $\theta$-independent noise channel~\cite{supplementary_material}. In this case, mixing $\ket{\psi_a}, \ket{\psi_{\bar a}}$ does not entail any QFI degradation within each two-dimensional subspace $\mathcal{H}_a$. 

\paragraph{Genuine multipartite entanglement witness.--} A mixed state exhibits genuine multipartite entanglement (GME) if it cannot be expressed as a convex combination of pure biseparable states~\cite{Ghne2009}. 
To establish that $\rhoout$ exhibits GME, we employ the criterion based on the Schmidt decomposition in operator space~\cite{Zhang2024}. Let
$\ket{\mu_{\rm max}}$ be the eigenvector of $\rhoout$ corresponding to the maximum eigenvalue $\mu_{\rm max} = \max_a \mu_+^{(a)}$. Then, the operator
$\hat{O} = \ketbra{\mu_{\rm max}}{\mu_{\rm max}}$ admits the operator Schmidt decomposition $\hat{O} = (1/2) \sum_{j=1}^4 \hat{G}_j^A \otimes \hat{G}_j^B$ for every bipartition $\mathcal A|\mathcal B$, with $k$ qubits in $\mathcal A$ and $N-k$ in $\mathcal B$. Explicitly, 
\begin{align}
        \hat{G}_1^{\: \mathcal C} &= \ketbra{a_1 \dots a_k}{a_1 \dots a_k}, \quad \hat{G}_2^{\: \mathcal C} = \ketbra{\bar{a}_1 \dots \bar{a}_k}{\bar{a}_1 \dots \bar{a}_k}, \notag \\
        \hat{G}_3^{\: \mathcal C} &= \left(\hat{G}_4^{\: \mathcal C}\right)^\dagger = e^{i \frac{\varphi_{\abs{a}}}{2}} \ketbra{a_1 \dots a_k}{\bar{a}_1 \dots \bar{a}_k}         
    \end{align}
for $\mathcal C = \mathcal{A}, \mathcal{B}$. Importantly, $\tr(\hat{G}_i^{\: \mathcal C} \hat{G}_j^{\: \mathcal C}) = \delta_{ij}$. Then, according to~\cite{Zhang2024}, the operator $\hat{W} := \hat{\id}_{2^N}/2 - \hat{O}$ is a witness of GME, meaning that $\tr(\hat{W} \hat{\rho})<0$ is a sufficient condition to guarantee GME of the state $\hat{\rho}$. As 
\begin{equation}
    \tr(\hat{W} \rhoout) = \frac{1}{2} - \mu_{\rm max} \leq - \frac{|\widetilde{\omega}_{\, \abs{a}}|}{2} < 0,
\end{equation}
the output state in Eq.~\eqref{eq:output_state} exhibits GME.

\paragraph{Bound on $S$.--} 
The channel in Eq.~\eqref{eq:sq_channel} achieves HS also because
$S$ in Eq.~\eqref{eq:S} grows at most linearly with $N$. To show this, we write
$S = [p(1-p)]^{N/2} \: \Xi$, where
\begin{equation}
    \Xi := \sum_{k=-N/2}^{N/2}
    \binom{N}{k+N/2}\frac{k^2}{\cosh(rk)},
\end{equation}
with $r := \ln(1-p)-\ln p$. Since $\cosh(x)\geq 1$ for all
$x\in\mathbb{R}$,
\begin{equation}
    \Xi \leq \sum_{k=-N/2}^{N/2}
    \binom{N}{k+N/2}k^2 = N2^{N-2}.
\end{equation}
Consequently,
\begin{equation}
    S \leq \frac{N}{4}R^N,
    \qquad
    R := 2\sqrt{p(1-p)} \leq 1.
    \label{eq:S_ineq}
\end{equation}
Therefore, $S=O(N)$ at most. Except for $p = 1/2$, we have
$R<1$, and hence $S$ is strongly suppressed in the large-$N$ limit. The upper bound $S = N R^N/4$ is saturated only at $p=1/2$, for which
\begin{equation}
    S\Big|_{p=1/2}
    = \frac{1}{2^{N+2}}\sum_{n=0}^{N}
    \binom{N}{n}(N-2n)^2
    = \frac{N}{4}.
\end{equation}

\paragraph{QFI for $\hat{\sigma}_\beta = \hat{\sigma}_\alpha$ and $\hat{\sigma}_\beta = \hat{\id}$.--} In these cases, HS cannot be achieved asymptotically as  $\mathcal{F}_Q^{\: \rm ext}[\rhoout] = O(N)$~\cite{supplementary_material}, but the QFI can scale superlinearly for $N$ finite. Assuming $|Z|<1$, the QFI reads as~\cite{supplementary_material}:
\begin{equation}
    \mathcal{F}_Q\left[\rhoout^{(\beta=\alpha)} \right] = N^2 \abs{Z}^{2N} \left[ \frac{\left(\partial_\theta \abs{Z}/\abs{Z}\right)^2}{1 - \abs{Z}^{2N}}  + (\partial_\theta \chi)^2 \right].
    \label{eq:qfi_alpha_equal_beta_and_id}
\end{equation}

\paragraph{Precision using local measurements.--}
The precision of parameter estimation depends on the type of measurement performed on the state. 
The QFI is obtained by maximizing the Fisher Information (FI) $\mathcal{F}[\hat{\rho},\{\hat{M}_x\}] :=
\sum_x [\partial_\theta \tr(\hat{\rho}\hat{M}_x)]^2/
\tr(\hat{\rho}\hat{M}_x)$~\cite{Fisher1922}
over all POVMs, with the maximum attained by the projective measurement onto the eigenbasis of the SLD~\cite{braunstein_prl_1994}. For certain output states, the QCRB can be saturated using just local measurements and classical communication~\cite{Zhou2020}. Local measurements of the operator $\hat{P}:=\ketbra{-_\alpha}{+_\alpha} + \ketbra{+_\alpha}{-_\alpha}$ on each qubit allow to achieve the HS for parallel unitary encoding~\cite{Giovannetti2004}. Let $\{ \hat{\Pi}_x \}$ be the projectors onto the eigenbasis of $\hat{P}^{\otimes N}$, and 
\begin{align}
    Z & =\abs{Z} e^{i\chi} := \sum_{a=0}^{2^{N}-1} \omega_{\abs{a}} g^{\: \abs{a}} e^{i \varphi_{\abs{a}}} = \sum_{n=0}^{N}  \binom{N}{n} \omega_n g^n e^{i \varphi_n} \notag \\
    & = p e^{i \phi_0} + g(1-p)e^{i \phi_1},
    \label{eq:Z_def}
\end{align}
with $\abs{Z} \in [0,1]$. The FI associated with measurements of $\hat{P}^{\otimes N}$ with $\Lambda_\theta^{\otimes N}$ as the encoding channel can be determined analytically~\cite{supplementary_material}, obtaining
\begin{align}
        &\mathcal{F}\left[ \rhoout, \{\hat{\Pi}_x\} \right] = N^2 \abs{Z}^{2N} \notag \\  
        & \qquad\times \frac{\left[\cos(N\chi) \partial_\theta \abs{Z}/\abs{Z}  -  \sin(N\chi) \partial_\theta \chi\right]^2}{1 - \abs{Z}^{2N} \cos^2(N\chi)} 
        \label{eq:fi_parity_operator}
\end{align}
for any $\hat{\sigma}_\alpha$ and $\hat{\sigma}_\beta$.
In contrast with the unitary case, the FI of Eq.~\eqref{eq:fi_parity_operator}  generally exhibits an asymptotic decay to zero with $N$, unless for $\abs{Z}=1$, i.e., for $\phi_{-} = \arccos(g) + 2k \pi$, $k \in \mathbb Z$. When this relation holds, one finds $\mathcal{F} [\rhoout, \{\hat{\Pi}_x\}]=N^2 (\partial_\theta \phi_0)^2$, and the HS is attained using local measurements. However, even for $\abs{Z}<1$, Eq.~\eqref{eq:fi_parity_operator} can show superlinear scaling with the size of the qubits' ensemble for finite values of $N$.

\begin{figure}[b]
    \centering
    \includegraphics[width=0.99\linewidth]{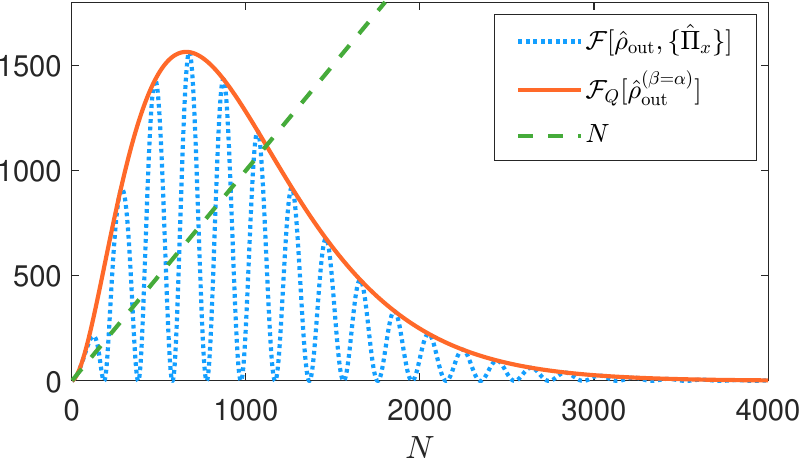}
    \caption{Comparison between the QFI obtained in the case $\hat{\sigma}_\beta = \hat{\sigma}_\alpha$ (orange solid line) [Eq.~\eqref{eq:qfi_alpha_equal_beta_and_id}] and the FI achieved by locally measuring $\hat{P}$ on each individual qubit (blue dotted line) [Eq.~\eqref{eq:fi_parity_operator}]. We set $\hat{\sigma}_\alpha = \hat{\sigma}_\beta = \hat{\sigma}_z$, $p=0.3$, $\phi_0 = \theta$, $\phi_1 = -0.2 \theta$, with $\theta = 0.1$. 
    }
    \label{fig:beta_equal_alpha_and_local_measurements}
\end{figure}

In Fig.~\ref{fig:beta_equal_alpha_and_local_measurements} we compare Eq.~\eqref{eq:qfi_alpha_equal_beta_and_id} (orange solid line) with the FI of Eq.~\eqref{eq:fi_parity_operator} achieved by local measurements of $\hat{P}$ on each individual qubit (blue dotted line). Both $\mathcal{F}_Q [\rhoout^{(\beta = \alpha)}]$ and $\mathcal{F}[\rhoout, \{ \hat{\Pi}_x \}]$ vanish in the large-$N$ limit. For small $N$ and $\theta$, their corresponding sensitivity to the parameter exceed the value of $N$ (green dashed line), thus demonstrating a metrological advantage even using a local measurement strategy.

\newpage
\onecolumngrid

\begin{center}
    {\LARGE \textbf{Supplemental Material}} 
\end{center}

\tableofcontents

\section{Derivation of output state}

In this section we derive the output state obtained by applying $N$ uncorrelated parallel copies of the single-qubit non-unitary channel $\Lambda_\theta$ given by the Kraus operators
\begin{equation}
    \hat K_0 = \sqrt{p} \, e^{i \frac{\phi_0}{2} \hat \sigma_\alpha}
    = p \, \hat U_\alpha [\phi_0(\theta)],
    \qquad
    \hat K_1 = \sqrt{1 - p} \, \hat \sigma_\beta e^{i \frac{\phi_1}{2}\hat{\sigma}_\alpha}
    = \sqrt{1 - p} \, \hat \sigma_\beta \hat U_\alpha [\phi_1(\theta)],
    \label{eq:sq_channel_supp}
\end{equation}
introduced in the main text [Eq.~(4)], to the $N$-qubit input state 
\begin{equation}
     \rhoin := \frac{1}{2} \left( 
     \ket{+_\alpha^{(N)}}\!\bra{+_\alpha^{(N)}} 
     +
     \ket{-_\alpha^{(N)}}\!\bra{-_\alpha^{(N)}} 
     +
     \ket{+_\alpha^{(N)}}\!\bra{-_\alpha^{(N)}}
     +
     \ket{-_\alpha^{(N)}}\!\bra{+_\alpha^{(N)}} 
     \right),
     \label{eq:input_state_supp}
\end{equation}
where $\ket{+_\alpha}$ and $\ket{-_\alpha}$ are the eigenvectors of $\hat{\sigma}_\alpha$ associated with its maximum and minimum eigenvalues, respectively. From now on, we will use the convenient notation $\ket{\pm_\alpha^{(N)}} := \ket{\pm_\alpha}^{\otimes N}$.
The overall channel operating on the $N$-qubit state is described by all possible tensor products of single-qubit operators, namely:
\begin{equation}
   \hat K_a^{(N)} = \bigotimes_{j = 1}^N \hat K_{a_j}
    \qquad
    \mathcal{K}_N := \left\{\hat K_a^{(N)} \right\}_{a = 0}^{2^N -1}.
    \label{eq:N_qubits_kraus_ops}
\end{equation}
Each digit $a_j\in\{0,1\}$ of the binary representation of $a$ specifies whether $\hat{K}_0$ or $\hat{K}_1$ acts on the $j$-th qubit. The single-qubit operators in Eq.~\eqref{eq:sq_channel_supp} apply on the eigenvectors of $\hat{\sigma}_\alpha$ as
\begin{align}
    \hat K_0 \ket{+_\alpha} &= \sqrt{p} \, e^{i \frac{\phi_0}{2}} \ket{+_\alpha}, 
    \qquad \: \: \:
    \hat K_1 \ket{+_\alpha} = \sqrt{1-p} \, e^{i \frac{\phi_1}{2}} \hat\sigma_\beta \ket{+_\alpha}, \\
    \hat K_0 \ket{-_\alpha} &= \sqrt{p} \, e^{- i \frac{\phi_0}{2}} \ket{-_\alpha},
    \qquad
    \hat K_1 \ket{-_\alpha} = \sqrt{1-p} \, e^{- i \frac{\phi_1}{2}} \hat\sigma_\beta \ket{-_\alpha}.
\end{align}
The form of the final state depends on the choice of $\hat{\sigma}_\beta \in \{ \id, \hat \sigma_x, \hat \sigma_y, \hat \sigma_z \}$. Specifically, we will now break down cases ($\hat{\sigma}_\beta \neq \hat \id$ and $\hat{\sigma}_\beta \neq \hat \sigma_\alpha$) and ($\hat{\sigma}_\beta = \hat \id$ or $\hat{\sigma}_\beta = \hat \sigma_\alpha$) as follows

\subsection{Output state when $\hat{\sigma}_\beta \neq \hat{\mathbb{1}}$ and $\hat{\sigma}_\beta \neq \hat{\sigma}_\alpha$
}

When $\hat{\sigma}_\beta \neq \hat \id$ and $\hat{\sigma}_\beta \neq \hat \sigma_\alpha$, the action of a generic $N$-qubit Kraus operator $\hat K_a^{(N)}$ on the $N$-qubit states $\ket{\pm_\alpha^{(N)}}$ is 
\begin{align}
    \hat K_a^{(N)} \ket{+_\alpha^{(N)}} &= g^{\frac{\abs{a}}{2}} \, p^{\frac{N-\abs{a}} {2}} e^{i \frac{N-\abs{a}}{2} \phi_0} (1-p)^{\frac{\abs{a}}{2}} e^{i\frac{\abs{a}}{2} \phi_1}  \ket{a}, \\
    \hat K_a^{(N)} \ket{-_\alpha^{(N)}} &= g^{\frac{\abs{a}}{2}} \, p^{\frac{N-\abs{a}} {2}} e^{- i \frac{N-\abs{a}}{2} \phi_0} (1-p)^{\frac{\abs{a}}{2}} e^{- i\frac{\abs{a}}{2} \phi_1}  \ket{\bar{a}}.
\end{align}
Here, $\abs{a}$ is the Hamming weight of $a$, namely the number of 1s inside the string given by the binary representation of $a$. Then, $\ket{a} = \bigotimes_j \ket{a_j}$ ($\ket{\bar{a}} = \bigotimes_j \ket{\bar{a}_j}$, with the bar denoting the bitwise negation) is a separable $N$-qubit state whose $j$-th qubit is in $\ket{+_\alpha}$ if $a_j=0$, and in $\ket{-_\alpha}$ if $a_j=1$. Finally, $g=\pm1$ depending on how $\hat{\sigma}_\beta$ operates on the eigenvectors of $\hat{\sigma}_\alpha$. For instance, if $(\hat{\sigma}_\alpha = \hat{\sigma}_z, \: \hat{\sigma}_\beta = \hat{\sigma}_x)$, then $g=1$; while if $(\hat{\sigma}_\alpha = \hat{\sigma}_z, \: \hat{\sigma}_\beta = \hat{\sigma}_y)$, then $g=-1$.

Therefore, the output state can be written as
\begin{align}
    \rhoout = \sum_{a = 0}^{2^N-1} \hat K_a^{(N)} \rhoin \left(\hat K_a^{(N)}\right)^\dagger =  \sum_{a = 0}^{2^N-1} \frac{\omega_{\abs{a}}}{2}  \left( \ketbra{a}{a} + \ketbra{\bar{a}}{\bar{a}} + g^{\abs{a}} e^{i \varphi_{\abs{a}}} \ketbra{a}{\bar{a}} + g^{\abs{a}} e^{- i \varphi_{\abs{a}}} \ketbra{\bar{a}}{a} \right),
    \label{eq:final_state_supp}
\end{align}
where we defined the binomial weights $\omega_{\abs{a}}$ and the accumulated phases $\varphi_{\abs{a}}$ as
\begin{equation}
\omega_{\abs{a}} := p^{N - \abs{a}} (1-p)^{\abs{a}},
\qquad
\varphi_{\abs{a}} := (N - \abs{a}) \phi_0 + \abs{a}\phi_1. \label{eq:varphi_a}
\end{equation}
Notice that $\omega_{\abs{a}}$ obeys the property $\omega_{\abs{\bar{a}}} = \omega_{N - \abs{a}}$.
While the input state in Eq.~\eqref{eq:input_state_supp} is supported on a two-dimensional subspace $\Span\left\{ \ket{+_\alpha^{(N)}}, \ket{-_\alpha^{(N)}} \right\}$, the output state in Eq.~\eqref{eq:final_state_supp} has full support on the $N$-qubit Hilbert space. This happens because $\hat{\sigma}_\beta$ anticommutes with $\hat{\sigma}_\alpha$, implying that $\hat{\sigma}_\beta \ket{\pm_\alpha} \propto \ket{\mp_\alpha}$. Therefore, the combined action of the $2^N$ Kraus operators maps the vectors $\ket{\pm_\alpha^{(N)}}$ to the basis $\{ \ket{a} \}_a$ of the $N$-qubit Hilbert space.

The state in Eq.~\eqref{eq:final_state_supp} can be expressed in a more compact way by defining $\ket{\psi_a} :=
(\ket{a} + g^{\abs{a}} \, e^{i\varphi_{\abs{a}}}\ket{\bar{a}})/\sqrt{2}$ and $\hat \rho_a = \ketbra{\psi_a}{\psi_a}$: 
\begin{equation}
   \rhoout = \sum_{a = 0}^{2^N-1} \omega_{\abs{a}} \hat{\rho}_{a}.
   \label{eq:rho_out_beta_neq_alpha_short}
\end{equation}
To be noticed that the overlap
\begin{align}
    \braket{\psi_a | \psi_b} =& \braket{a|b} + e^{i(\varphi_{\abs{b}} - \varphi_{\abs{a}})}\braket{\bar{a}|\bar{b}} + g^{\abs{a}}\,e^{- i \varphi_{\abs{a}}} \braket{\bar{a}|b} + g^{\abs{a}}\,e^{i \varphi_{\abs{b}}} \braket{a|\bar{b}} = \delta_{ab} + g^{\abs{a}} \left( e^{-\varphi_{\abs{a}}} + e^{\varphi_{\abs{b}}} \right) \delta_{\bar{a} b}
\end{align}
is nonzero only for $b=a$ or $b = \bar{a}$ since the vectors $\{ \ket{a} \}_{a=0}^{2^N-1}$ are orthonormal. This implies that
\begin{equation}
    \abs{\braket{\psi_a | \psi_b}}^2 = 
    \begin{cases}
        1 \quad & \text{for } b = a, \\
        \frac{1 + \cos (N\phi_+)}{2}  \quad & \text{for } b = \bar{a}, \\
        0 \quad & \text{for } b \neq a, \bar{a}. 
    \end{cases}
\end{equation}

\subsection{Output state when $\hat{\sigma}_\beta = \hat{\id}$ or $\hat{\sigma}_\beta = \hat{\sigma}_\alpha$}

When $\hat{\sigma}_\beta = \hat \id$ or $\hat{\sigma}_\beta = \hat \sigma_\alpha$, the effect of a generic $N$-qubit Kraus operator $\hat{K}_a^{(N)}$ on the $N$-qubit states $\ket{\pm_\alpha^{(N)}}$ is given by
\begin{align}
    \hat K_a^{(N)} \ket{+_\alpha^{(N)}} &= p^{\frac{N-\abs{a}} {2}} e^{i \frac{N-\abs{a}}{2} \phi_0} (1-p)^{\frac{\abs{a}}{2}} e^{i\frac{\abs{a}}{2} \phi_1}  \ket{+_\alpha^{(N)}}, \\
    \hat K_a^{(N)} \ket{-_\alpha^{(N)}} &= g^{\abs{a}}\, p^{\frac{N-\abs{a}} {2}} e^{- i \frac{N-\abs{a}}{2} \phi_0} (1-p)^{\frac{\abs{a}}{2}} e^{- i\frac{\abs{a}}{2} \phi_1}  \ket{-_\alpha^{(N)}},
\end{align}
where $g=1$ if $\hat{\sigma}_\beta = \id$, and $g=-1$ if $\hat{\sigma}_\beta = \hat \sigma_\alpha$. Since in this case $\ket{\pm_\alpha^{(N)}}$ are common eigenvectors of all Kraus operators $\{ \hat{K}_a^{(N)} \}_a$, the support of the final state coincides with that of the initial state $\Span\left\{ \ket{+_\alpha^{(N)}}, \ket{-_\alpha^{(N)}} \right\}$. In particular, 
\begin{align}
\rhoout
=& \sum_{a = 0}^{2^N-1} \hat K_a^{(N)} \rhoin \left(\hat K_a^{(N)}\right)^\dagger =
\frac{1}{2}\left(
   \ketbra{+_\alpha^{(N)}}{+_\alpha^{(N)}}
    + \ketbra{-_\alpha^{(N)}}{-_\alpha^{(N)}} + Z^N
    \ketbra{+_\alpha^{(N)}}{-_\alpha^{(N)}}
    + (Z^*)^N
    \ketbra{-_\alpha^{(N)}}{+_\alpha^{(N)}}
\right),
\label{eq:rhoout_beta_equal_alpha}
\end{align}
where
\begin{equation}
    Z := \left(\sum_{a=0}^{2^{N}-1} \omega_{\abs{a}} g^{\: \abs{a}} e^{i \varphi_{\abs{a}}} \right)^{\frac{1}{N}} 
    = \left( \sum_{n=0}^{N}  \binom{N}{n} (p \, e^{i \phi_0})^{N-n} \left[ g(1-p) e^{i\phi_1}\right]^n\right)^{\frac{1}{N}} = p \, e^{i \phi_0} + g(1-p)e^{i \phi_1}
    \label{eq:Z_def}
\end{equation}
is evaluated by applying the Newton's binomial formula. Even in this case the output state can be written in a more compact form by introducing the vector $\ket{\psi_Z} := (\ket{+_\alpha^{(N)}} + Z^N\ket{-_\alpha^{(N)}})/\sqrt{2}$, i.e., $\hat \rho_Z := \ketbra{\psi_Z}{\psi_Z}$.

Note that the output state is pure when
\begin{equation}
    \abs{Z} = \sqrt{1 - 2p(1-p)[1-g\cos\phi_-]}
\end{equation}
is equal to $1$, which happens for $\phi_- = \arccos g + 2k \pi$, with $k \in \mathbb{Z}$. In particular, it happens for $\phi_- = 2k\pi$ when $g=1$, and for $\phi_- = (2k+1)\pi$ when $g=-1$. These cases correspond to a unitary encoding channel.

\section{Extended channel QFI with non-unitary encoding}

In this section, we derive the extended channel QFI for the non-unitary channel described by the operators in \eq{eq:N_qubits_kraus_ops}. Since this quantity provides an upper bound of the QFI, the quadratic scaling of the extended channel QFI with the number of qubits $N$ is a necessary condition for the QFI to attain the Heisenberg Scaling (HS). 

\subsection{Operator norm}

The operator norm of an operator $\hat{O}$ is a real positive number defined through the vector norm as 
\begin{equation}
     \| \hat{O} \| := \sup_{\ket{\psi} \: :\: \| \ket{\psi} \| \leq 1} \left\| \hat{O} \ket{\psi} \right\|,
     \label{eq:operator_norm}
\end{equation}
where the supremum is taken over all the vectors $\ket{\psi}\in\mathcal{H}$, with $\mathcal{H}$ being a two-dimensional Hilbert space, whose 2-norm, defined as $\|\ket{\psi}\|=\sqrt{\braket{\psi|\psi}}$, is lower or equal than unity. In this case, the operator norm can be expressed as
\begin{equation}
     \| \hat{O} \| = \sqrt{\lambda_{\rm max}(\hat{O}^\dagger \hat{O})},
     \label{eq:operator_norm_euclid}
\end{equation}
where $\lambda_{\rm max}(\hat{O}^\dagger \hat{O})$ is the largest eigenvector of $\hat{O}^\dagger \hat{O}$. Since $\hat{O}^\dagger \hat{O}$ is Hermitian and semi-definite positive, all its eigenvalues are real and non negative. In what follows, we will express the operator norm of an operator $\hat{O}$ as a complex linear combination of Pauli matrices:
\begin{equation}
    \hat{O} = c_0 \hat{\id} + \sum_{j=1}^3 c_j \hat{\sigma}_j
    = c_0 \hat{\id} + \boldsymbol{c} \cdot \boldsymbol{\sigma},
    \qquad c_j \in \mathbb{C} \quad (j=0,\dots,3),
\end{equation}
where $\boldsymbol{c}=(c_1,c_2,c_3)$, $\boldsymbol{\sigma}=(\hat{\sigma}_x,\hat{\sigma}_y,\hat{\sigma}_z)$, and $\cdot$ denotes the dot product.
Using $(\boldsymbol{a} \cdot \boldsymbol{\sigma})(\boldsymbol{b} \cdot \boldsymbol{\sigma}) 
= (\boldsymbol{a}\cdot\boldsymbol{b})\hat{\id}
+i(\boldsymbol{a}\times\boldsymbol{b})\cdot\boldsymbol{\sigma}$, we have
\begin{equation}
    \hat{O}^\dagger \hat{O} = \sum_{j=0}^4 \abs{c_j}^2 \hat{\id} + [c_0^* \boldsymbol{c} + c_0 \boldsymbol{c}^* + i( \boldsymbol{c}^* \times \boldsymbol{c})] \cdot \boldsymbol{\sigma}.
\end{equation}
The eigenvalues of $\hat{O}^\dagger \hat{O}$ are evaluated by solving the characteristic equation $\det(\hat{O}^\dagger \hat{O} - \lambda \hat{\id}) = 0$, which yields
\begin{equation}\label{eq:lambda_pm}
    \lambda_{\pm} = \sum_{j=0}^4 \abs{c_j}^2 \pm \abs{c_0^* \boldsymbol{c} + c_0 \boldsymbol{c}^* + i( \boldsymbol{c}^* \times \boldsymbol{c})}.
\end{equation}
By direct substitution of \eq{eq:lambda_pm} into \eq{eq:operator_norm_euclid}, the operator norm $\| \hat{O} \|$ reads as
\begin{equation}
    \| \hat{O} \| = \sqrt{\lambda_+} = \sqrt{\sum_{j=0}^4 \abs{c_j}^2 + \abs{c_0^* \boldsymbol{c} + c_0 \boldsymbol{c}^* + i( \boldsymbol{c}^* \times \boldsymbol{c})}}.
    \label{eq:operator_norm_pauli_generic}
\end{equation}
If $\hat{O}$ is Hermitian, then all $c_j$ are real, hence $\boldsymbol{c}^* \times \boldsymbol{c} =\boldsymbol{c} \times \boldsymbol{c} = 0$. In this case, \eq{eq:operator_norm_pauli_generic} simplifies as
\begin{equation}
    \| \hat{O} \| = \sqrt{\sum_{j=0}^4 \abs{c_j}^2 + 2\abs{c_0 \boldsymbol{c}}} = \sqrt{\abs{c_0}^2 + \abs{\boldsymbol{c}}^2 + 2 \abs{c_0} \abs{\boldsymbol{c}}} = \sqrt{(\abs{c_0} + \abs{\boldsymbol{c}})^2} = \abs{c_0} + \sqrt{\sum_{j=1}^3 c_j^2}\,.
    \label{eq:operator_norm_pauli_hermitian}
\end{equation}

\subsection{Extended channel QFI and Kraus representation}

In the case of a parallel strategy, corresponding to $N$ uncorrelated copies of $\Lambda_\theta$ applied to $N$ qubits, the extended channel QFI takes the form
\begin{equation}
    \ExtQfiLambda = 4 \min_{\tilde{\mathcal{K}}} \left[ N \norm{\hat{A}_{\tilde{\mathcal{K}}}} + N(N-1) \norm{\hat{B}_{\tilde{\mathcal{K}}}}^2 \right].
    \label{eq:extended_channel_qfi_supp}
\end{equation}
The minimization in \eq{eq:extended_channel_qfi_supp} is performed across all the equivalent Kraus representations
$\tilde{\mathcal{K}} = \{ \hat{K}_a' = \sum_b V_{a b} \hat{K}_b \}_{a=0}^{r-1}$, where $\hat V$ is a (possibly $\theta$-dependent) unitary $r \times r$ operator, with $r$ denoting the channel rank of $\Lambda_\theta$. The optimization over equivalent Kraus representations is required because the QFI of a mixed state is obtained by minimizing the QFI over all its purifications, where the different purifications correspond to the gauge freedom in the Kraus representation~\cite{Escher2011, Stinespring1955}. 
In \eq{eq:extended_channel_qfi_supp}, $\hat{A}_{\tilde{\mathcal{K}}}$ and $\hat{B}_{\tilde{\mathcal{K}}}$ are Hermitian operators defined as
\begin{equation}
    \hat{A}_{\tilde{\mathcal{K}}} = \sum_a (\partial_\theta \hat{K}_a')^\dagger \partial_\theta \hat{K}_a'
    \quad \text{and} \quad
    \hat{B}_{\tilde{\mathcal{K}}} = i\sum_a (\partial_\theta \hat{K}_a')^\dagger \hat{K}_a',
\end{equation} 
where $\norm{\cdot}$ denotes the operator norm. Similar bounds are valid also for more sophisticated encoding schemes~\cite{albarelli2025}.
 
The change of representation transforms the operators $A_{\mathcal{K}}$ and $B_{\mathcal{K}}$ as
\begin{align}
    \hat{A}_{\tilde{\mathcal{K}}} &= \sum_a (\partial_\theta \hat{K}_a')^\dagger (\partial_\theta \hat{K}_a') = \sum_{abc} \left(\partial_\theta V_{ab}\hat{K}_b + V_{ab} \partial_\theta \hat{K}_b\right)^\dagger \left(\partial_\theta V_{ac}\hat{K}_c + V_{ac} \partial_\theta \hat{K}_c\right)  \notag \\
    &= \sum_{abc} \left(
    \partial_\theta V_{ab}^* \partial_\theta V_{ac} \hat{K}_b^\dagger \hat{K}_c  
    +
    \partial_\theta V_{ab}^* V_{ac} \hat{K}_b^\dagger \partial_\theta \hat{K}_c
    +
    V_{ab}^* \partial_\theta V_{ac} \partial_\theta \hat{K}_b^\dagger \hat{K}_c
    +
    V_{ab}^* V_{ac} \partial_\theta  \hat{K}_b^\dagger \partial_\theta  \hat{K}_c
    \right) \notag \\
    &= \sum_{bc}  (\partial_\theta \hat{V}^\dagger \partial_\theta\hat{V})_{bc} \hat{K}_b^\dagger \hat{K}_c  + \sum_{bc} (\partial_\theta \hat{V}^\dagger \hat{V})_{bc} \hat{K}_b^\dagger \partial_\theta \hat{K}_c
    + \sum_{bc} (\hat{V}^\dagger \partial_\theta \hat{V})_{bc} \partial_\theta \hat{K}_b^\dagger \hat{K}_c + 
    \sum_{bc} (\hat{V}^\dagger \hat{V})_{bc} \partial_\theta \hat{K}_b^\dagger \partial_\theta  \hat{K}_c,  \\
    \hat{B}_{\tilde{\mathcal{K}}} &= - i \sum_a (\partial_\theta \hat{K}_a')^\dagger  \hat{K}_a' = - i \sum_{abc} \left[\partial_\theta V_{ab}\hat{K}_b + V_{ab} \partial_\theta \hat{K}_b\right]^\dagger V_{ac}\hat{K}_c = \notag \\
    &= - i \sum_{abc} \left( \partial_\theta V_{ab}^* V_{ac} \hat{K}_b^\dagger \hat{K}_c + V_{ab}^* V_{ac} \partial_\theta \hat{K}_b^\dagger \hat{K}_c \right)  \notag \\
    &= - i \sum_{bc} (\partial_\theta\hat{V}^\dagger \hat{V})_{bc} \hat{K}_b^\dagger \hat{K}_c - i \sum_{bc} (\hat{V}^\dagger \hat{V})_{bc} \partial_\theta \hat{K}_b^\dagger  \hat{K}_c.
\end{align}
It is worth noting here that the partial derivative symbol is only applied to the first quantity on its right. If $V$ does not depend on $\theta$, $\hat{A}_{\tilde{\mathcal{K}}}$ and $\hat{B}_{\tilde{\mathcal{K}}}$ are independent of the chosen Kraus representation. 
Since $\hat{V}$ is unitary and the operator $\hat{h} := i \hat{V}^\dagger \partial_\theta \hat{V}$ is Hermitian,
we have that $(\hat{V}^\dagger \hat{V})_{bc} = \delta_{bc}$, $i(\hat{V}^\dagger \partial_\theta \hat{V})_{bc} = - i( \partial_\theta \hat{V}^\dagger \hat{V})_{bc} = h_{bc}$ and $(\partial_\theta \hat{V}^\dagger \partial_\theta \hat{V})_{bc} = (\partial_\theta \hat{V}^\dagger \hat{V} \hat{V}^\dagger \partial_\theta \hat{V})_{bc} =(\hat{h}^2)_{bc}$. Therefore, the transformed operators can be rewritten as:
\begin{align}
    \hat{A}_{\tilde{\mathcal{K}}} &= \hat{A}_{\mathcal{K}} -i \sum_{bc} h_{bc} \left( \partial_\theta \hat{K}_b^\dagger \hat{K}_c - \hat{K}_b^\dagger \partial_\theta \hat{K}_c\right) + \sum_{bc}(\hat{h}^2)_{bc} \hat{K}_b^\dagger \hat{K}_c, 
    \label{eq:AK_transform}
    \\
    \hat{B}_{\tilde{\mathcal{K}}} &= \hat{B}_{\mathcal{K}} + \sum_{bc} h_{bc} \hat{K}_b^\dagger \hat{K}_c.
    \label{eq:BK_transform}
\end{align}
Equation~\eqref{eq:BK_transform} leads to a necessary condition for the QFI to attain HS, as discussed in the main text. Namely, the requirement that no Hermitian $r\times r$ operator $\hat{h}$ satisfies~\cite{DemkowiczDobrzaski2012}
\begin{equation}
    \sum_{a,b=1}^{r} h_{a b} \hat{K}_a^\dagger \hat{K}_b = \hat{B}_{\mathcal{K}}.
    \label{eq:necessary_condition_hs_supp}
\end{equation}
This condition is equivalent to require that no equivalent Kraus representations can be found such that $\hat{B}_{\tilde{\mathcal{K}}}$ is vanishing. For a full-rank channel, $\mathcal{K}$ forms a basis of the operator space, thus one can always find an $\hat{h}$ such that $\hat{B}_{\tilde{\mathcal{K}}} - \sum_{bc} h_{bc} \hat{K}_b^\dagger \hat{K}_c = 0$. Consequently, in such a case, the scaling is limited to Shot-Noise Scaling (SNS)~\cite{Fujiwara2008}.

As presented in the Appendix, \eq{eq:necessary_condition_hs_supp} can be reformulated in terms of the linear application $\Gamma_{\mathcal{K}} : \Her (\mathcal{M}_{r} (\mathbb{C}))  \to  \Her (\mathcal{M}_{d} (\mathbb{C}))$, $\hat{h} \mapsto \sum_{a,b=0}^{r-1} h_{ab} \hat{K}_a^\dagger \hat{K}_b$, with $\Her (\mathcal{M}_{\ell} (\mathbb{C}))$ being the vector space of the Hermitian $\ell \times \ell$ operators. Thus, the QFI can grow as $O(N^2)$ only if
\begin{equation}
    B_\mathcal{K} \notin \im (\Gamma_\mathcal{K}),
    \label{eq:necessary_condition_hs_hnks}
\end{equation}
where $\im (\Gamma_\mathcal{K})$ denotes the image of $\Gamma_\mathcal{K}$.
For a rank-2 encoding channel $\mathcal{K} = \{K_0,K_1\}$, the operator $\hat h \in \Her (\mathcal{M}_{2 \times 2} (\mathbb{C}))$ can be parametrized as a real linear combination of the Pauli matrices:
\begin{equation}
    \hat h =
    \begin{pmatrix}
        l + z & x - i y \\
        x + i y &l - z
    \end{pmatrix}
\end{equation}
with $l,x,y,z \in \mathbb{R}$. Hence, the image of the linear application $\Gamma_{\mathcal{K}}$ is
\begin{align}
    \text{Im}(\Gamma_\mathcal{K}) &= (l+z) \hat K_0^\dagger \hat K_0 + (x-iy) \hat K_0^\dagger \hat K_1 + (x+iy) \hat  K_1^\dagger \hat  K_0 + (l-z) \hat K_1^\dagger \hat K_1 \notag  \\
    &= l \, \hat{\id}_{d^2}  + x (\hat K_1^\dagger \hat  K_0 + \hat K_0^\dagger \hat K_1) + iy (\hat K_1^\dagger \hat K_0 - \hat K_0^\dagger \hat K_1) + z (\hat K_0^\dagger \hat K_0 - \hat K_1^\dagger \hat K_1).
\end{align}
As a result, the HS is attained only if
\begin{equation}
    B_\mathcal{K} \notin \Span_{\mathbb{R}} 
    \left\{
    \hat{\id}_{d^2}, 
    \hat K_1^\dagger \hat  K_0 + \hat K_0^\dagger \hat K_1, 
    i (\hat K_1^\dagger \hat K_0 - \hat K_0^\dagger \hat K_1),  
    \hat K_0^\dagger \hat K_0 - \hat K_1^\dagger \hat K_1 \right\}.
    \label{eq:HS_hnls}
\end{equation}

\subsection{Evaluation of the extended channel QFI for the non-unitary encoding channel of Eq.~\eqref{eq:sq_channel_supp}}

We first calculate the operators $\hat{A}_{\mathcal{K}}$ and $\hat{B}_{\mathcal{K}}$ for each channel in Eq.~\eqref{eq:N_qubits_kraus_ops}, using the Kraus representations given in Eq.~\eqref{eq:sq_channel_supp}.
Since $[\hat \sigma_\alpha, \hat U_\alpha] = 0$, the derivatives of the single-qubit Kraus operators are
\begin{equation}
    \partial_\theta \hat K_0 = i\sqrt{p} \frac{\partial_\theta \phi_0}{2} \hat \sigma_\alpha \hat U_\alpha[\phi_0], 
    \qquad
    \partial_\theta \hat K_1 = i \sqrt{1-p} \frac{\partial_\theta \phi_1}{2} \hat \sigma_\beta \hat \sigma_\alpha \hat U_\alpha[\phi_1].
\end{equation}
Therefore we obtain
    \begin{align}
        \hat A_\mathcal{K} &= \sum_{a=0,1} \partial_\theta \hat{K}_a^\dagger \partial_\theta \hat{K}_a  = \frac{1}{4} \left[ p \left( \partial_\theta \phi_0 \right)^2 + (1-p)\left( \partial_\theta \phi_1 \right)^2 \right]  \hat{\id} ,
        \label{eq:A_standard_rep}
        \\
        \hat B_\mathcal{K} & = i \sum_{a=0,1}   \partial_\theta \hat{K}_a^\dagger  \hat{K}_a = \frac{1}{2} \left[ p \partial_\theta \phi_0  + (1-p) \partial_\theta \phi_1 \right] \hat{\sigma}_\alpha.
        \label{eq:B_standard_rep}
    \end{align}
We now determine whether there exists a $2\times2$ Hermitian operator $\hat{h} = i \hat{V}^\dagger \partial_\theta \hat{V}$, associated with a Kraus representation $\tilde{\mathcal{K}} = \{ \hat{K}_a' = \sum_b V_{a b} \hat{K}_b \}_{a=0}^{1}$, such that $\hat{B}_{\tilde{\mathcal{K}}}=0$. We are now going to calculate \eq{eq:BK_transform} and at the same time analyze how $\hat{A}_{\tilde{\mathcal{K}}}$ changes accordingly.
It is convenient to introduce the operator
\begin{equation}
    \hat T(\alpha, \beta) := \hat U_\alpha^\dagger[\phi_0] \hat{\sigma}_\beta \hat U_\alpha[\phi_1] = e^{- i \frac{\phi_0}{2} \hat \sigma_\alpha} \hat{\sigma}_\beta e^{+ i \frac{\phi_1}{2} \hat \sigma_\alpha},
\end{equation}
which allows us to write the following expressions in a more compact form:
\begin{equation}
\begin{cases}
    \hat K_0^\dagger \hat K_0 = p \hat \id, \\
    \hat K_1^\dagger \hat K_1 = (1-p) \hat \id, \\
    \hat K_0^\dagger \hat K_1 = (\hat K_1^\dagger \hat K_0)^\dagger = \sqrt{p(1-p)} \hat T,
\end{cases}
\qquad
\begin{cases}
    \partial_\theta \hat{K}_0^\dagger \hat{K}_0 =  (\hat{K}_0^\dagger \partial_\theta \hat{K}_0)^\dagger =  - i p \partial_\theta \phi_0 \hat{\sigma}_\alpha /2, \\
    \partial_\theta \hat{K}_1^\dagger \hat{K}_1 =  (\hat{K}_1^\dagger \partial_\theta \hat{K}_1)^\dagger =  - i (1-p) \partial_\theta \phi_1 \hat{\sigma}_\alpha /2, \\
    \partial_\theta \hat{K}_0^\dagger \hat{K}_1 = (\hat{K}_1^\dagger \partial_\theta \hat{K}_0)^\dagger = -i \sqrt{p(1-p)} \partial_\theta \phi_0 \hat{\sigma}
    _\alpha \hat{T} /2, \\
    \partial_\theta \hat{K}_1^\dagger \hat{K}_0 = (\hat{K}_0^\dagger \partial_\theta \hat{K}_1)^\dagger = -i \sqrt{p(1-p)} \partial_\theta \phi_1  \hat{\sigma}_\alpha \hat{T}^\dagger /2.
\end{cases}
\end{equation}
Substituting these expressions into the general forms of $\hat A_{\tilde{\mathcal{K}}}$ and $\hat B_{\tilde{\mathcal{K}}}$ (see \eq{eq:AK_transform} and \eq{eq:BK_transform}), we obtain
\begin{align}
    \hat B_{\tilde{\mathcal{K}}} =&  \hat B_{\mathcal{K}} + (ph_{00} + (1-p) h_{11}) \hat \id +  \sqrt{p(1-p)} \left( h_{01} \hat{T} + h_{10} \hat{T}^\dagger \right),
    \label{eq:BK_tilde_our_map}
    \\
    \hat A_{\tilde{\mathcal{K}}}= & \hat A_{\mathcal{K}}  - [h_{00}p \partial_\theta \phi_0 + h_{11}(1-p) \partial_\theta \phi_1 ] \hat \sigma_\alpha 
    -\frac{\sqrt{p(1-p)}}{2} \left[ 
    \partial_\theta \phi_0 \left(h_{01} \hat \sigma_\alpha \hat{T} + h_{10} \hat{T}^\dagger \hat \sigma_\alpha  \right) 
    + \partial_\theta \phi_1 \left( h_{01}  \hat{T} \hat \sigma_\alpha + h_{10} \hat \sigma_\alpha \hat{T}^\dagger \right)
    \right] \notag \\
    &
    + [p (h^2)_{00} + (1-p)(h^2)_{11}] \hat \id 
    +\sqrt{p(1-p)} \left( (h^2)_{01} \hat{T} + (h^2)_{10} \hat{T}^\dagger \right). 
    \label{eq:AK_tilde_our_map}
\end{align}

\subsubsection{Extended channel QFI when $\hat{\sigma}_\beta \neq \hat{\id}$ and $\hat{\sigma}_\beta \neq \hat{\sigma_\alpha}$}

In this case, $\{ \hat{\sigma}_\alpha, \hat{\sigma}_\beta \} = 0$, so
\begin{align}
    \hat{T} &= \left( \cos \frac{\phi_0}{2} \hat{\id} - i \sin \frac{\phi_0}{2} \hat{\sigma}_\alpha \right) \hat{\sigma}_\beta \left( \cos \frac{\phi_1}{2} \hat{\id} +i \sin \frac{\phi_1}{2} \hat{\sigma}_\alpha \right) \notag \\
    &=
    \left(\cos \frac{\phi_0}{2} \cos \frac{\phi_1}{2} - \sin \frac{\phi_0}{2} \sin  \frac{\phi_1}{2} \right) \hat{\sigma}_\beta 
    + \left( \cos \frac{\phi_0}{2} \sin \frac{\phi_1}{2} + \sin \frac{\phi_0}{2} \cos \frac{\phi_1}{2}\right) \varepsilon_{\alpha \beta \gamma} \hat{\sigma}_\gamma \notag \\
    &= \cos\frac{\phi_+}{2}\,\hat{\sigma}_\beta +\sin\frac{\phi_+}{2}\,\varepsilon_{\alpha\beta\gamma}\hat{\sigma}_\gamma.
\end{align}
where $\phi_+ := \phi_0+\phi_1$ and $\varepsilon_{\alpha \beta \gamma}$ is the Levi-Civita symbol. We have shown that $\hat T$ can be expressed as a linear combination of $\hat \sigma_\beta$ and $\hat \sigma_\gamma$, where $\alpha, \beta, \gamma$ are all distinct. 
The same holds for all the terms in \eq{eq:AK_tilde_our_map} involving operators $\hat T \hat \sigma_\alpha$, $\hat \sigma_\alpha \hat T$ and their Hermitian conjugates.

To assess whether HS scaling is possible, we express the operator $\hat{B}_{\mathcal{K}}$ and its norm in the basis of the Pauli matrices:
\begin{align}
    \hat B_{\tilde{\mathcal{K}}} = c_0 \hat \id + c_\alpha \hat \sigma_\alpha + c_\beta \hat \sigma_\beta + c_\gamma \hat \sigma_\gamma,
    \qquad
    \| \hat B_{\tilde{\mathcal{K}}} \| = \abs{c_0} + \sqrt{\sum_{j=\alpha, \beta, \gamma} c_j^2},
    \label{eq:min_BK_condition}
\end{align}
where $c_0 = ph_{00} + (1-p) h_{11}$ and $c_\alpha = [ p \partial_\theta \phi_0  + (1-p) \partial_\theta \phi_1 ]/2$, while  $c_\beta=c_\gamma=0$ when $h_{01} = h_{10} = 0$ [see \eq{eq:BK_tilde_our_map}]. On the other hand, the coefficient $c_\alpha$ is independent of $\hat h$, thus it can never be zero, unless $p \partial_\theta \phi_0  + (1-p) \partial_\theta \phi_1 =0$. 
This proves that $\|\hat{B}_{\tilde{\mathcal{K}}}\|\neq 0$ for any choice of $\hat{h}$, thereby establishing the necessary condition for the QFI to attain HS. To eliminate the term proportional to $\hat{\id}$, we must choose $h_{00}$ and $h_{11}$ such that 
\begin{equation}
    c_0 = p \, h_{00} + (1-p) h_{11} = 0.
    \label{eq:Bk_h_condition}
\end{equation}
The possibility of achieving HS is further supported by the fact that this channel satisfies Eq.~\eqref{eq:HS_hnls}. Indeed, in this case, this condition becomes
\begin{equation}
    \hat{B}_{\mathcal{K}} \notin \Span_{\mathbb{R}} \left\{ \hat{\id},  \sqrt{p(1-p)}(\hat{T} + \hat{T}^\dagger), -i \sqrt{p(1-p)}(\hat{T} - \hat{T}^\dagger)\right\} = \Span_{\mathbb{R}} \left\{\hat{\id}, \Re (\hat{T}), \Im(\hat{T}) \right\},
    \label{eq:Bk_our_cond}
\end{equation}
where $\Re(\cdot)$ and $\Im(\cdot)$ denote the real and impaginary parts, respectively.
Since $\hat{B}_{\mathcal{K}} \propto \hat{\sigma}_\alpha$ while $\hat{T}$ is a linear combination of $\hat{\sigma}_\beta$ and $\hat{\sigma}_\gamma$, \eq{eq:Bk_our_cond} is verified. 

Given the structure of the operators $\hat T \hat \sigma_\alpha$ and $\hat \sigma_\alpha \hat T$ in \eq{eq:AK_tilde_our_map}, the condition $h_{01} = h_{10}=0$ also eliminates the contributions of the components of $\hat{\sigma}_\beta$ and $\hat{\sigma}_\gamma$ to the operator norm of $\hat{A}_{\tilde{\mathcal{K}}}$. 
Hence, when $\hat{h}$ is diagonal we get
\begin{equation}
    \hat A_{\tilde{\mathcal{K}}} = \frac{1}{4} \left[ p \left( (\partial_\theta \phi_0)^2 + 4 h_{00}^2 \right) + (1-p)\left( (\partial_\theta \phi_1 )^2 + 4 h_{11}^2 \right) \right] \hat \id - [h_{00}p \partial_\theta \phi_0 + h_{11}(1-p) \partial_\theta \phi_1 ]\hat \sigma_\alpha.
\end{equation}
As $h_{00}$ and $h_{11}$ must be real, the minimization of $\norm{A_{\tilde{\mathcal{K}}}}$ is achieved for $h_{00} = h_{11} = 0$, which also satisfies \eq{eq:Bk_h_condition}. Therefore, the optimal operator $\hat h$ is the null operator, and the extended channel QFI is defined by the Kraus representation we considered in \eq{eq:sq_channel_supp}. Hence, we can write
\begin{align}
    \min_{\tilde{\mathcal{K}}} \| A_{\tilde{\mathcal{K}}} \|  = \| A_\mathcal{K} \| &= \norm{\sum_{a=0,1} \partial_\theta \hat{K}_a^\dagger \partial_\theta \hat{K}_a} = \frac{1}{4} \left[ p \left( \partial_\theta \phi_0 \right)^2 + (1-p)\left( \partial_\theta \phi_1 \right)^2 \right]  
        \label{eq:omega_n_tildeorm}
        \\
        \min_{\tilde{\mathcal{K}}} \| B_{\tilde{\mathcal{K}}} \|  =\| B_\mathcal{K} \|& = \norm{i \sum_{a=0,1}   \partial_\theta \hat{K}_a^\dagger  \hat{K}_a} = \frac{1}{2} \left[ p \partial_\theta \phi_0  + (1-p) \partial_\theta \phi_1 \right] 
        \label{eq:B_norm}
\end{align}
which come directly from \eq{eq:A_standard_rep} and \eq{eq:B_standard_rep} by considering that $\|\hat \id\| = \|\hat \sigma_\alpha \| = 1$.
As a consequence, the extended QFI becomes
\begin{align}
    \ExtQfiLambda =& 4 \min_{\tilde{\mathcal{K}}} \left[ N \norm{\hat{A}_{\tilde{\mathcal{K}}}} + N(N-1) \norm{\hat{B}_{\tilde{\mathcal{K}}}}^2 \right]
    =
    4 \left[ N \min_{\tilde{\mathcal{K}}} \norm{\hat{A}_{\tilde{\mathcal{K}}}} + N(N-1) \min_{\tilde{\mathcal{K}}} \norm{\hat{B}_{\tilde{\mathcal{K}}}}^2 \right]
    \notag
    \\
    =&
    4 \left[ N \norm{\hat{A}_{\mathcal{K}}} + N(N-1) \norm{\hat{B}_{\mathcal{K}}}^2 \right]
    \notag
    \\
    =& 4 \left[ N \frac{1}{4} \left[ p \left( \partial_\theta \phi_0 \right)^2 + (1-p)\left( \partial_\theta \phi_1 \right)^2 \right]   + N(N-1) \frac{1}{4} \left[ p \partial_\theta \phi_0  + (1-p) \partial_\theta \phi_1 \right]^2  \right] 
    \notag
    \\
    =& N^2 \left[ p \partial_\theta \phi_0  + (1-p) \partial_\theta \phi_1 \right]^2 + N p (1-p) \left( \partial_\theta \phi_- \right)^2 
    \notag \\
    =& C_1 N^2 + C_2 N
    \label{eq:ext_channel_qfi}
\end{align}
where $\phi_-:=\phi_0-\phi_1$, while $C_1$ and $C_2$ are the constants defined in the main text.
We emphasize that the two terms in the first line can be minimized independently, since both minima are attained for the same choice of $\tilde{\mathcal{K}}$ ($\hat{h}$). 

Although this quantity contains a term that scales quadratically with $N$, it is asymptotically bounded from above by the QFI achievable with the better-performing of the two unitary encodings, $\hat{U}_\alpha[\phi_0]$ and $\hat{\sigma}_\beta\hat{U}[\phi_1]$, which yield $\mathcal{F}_Q[\rhoout]=N^2(\partial_\theta\phi_0)^2$ and $\mathcal{F}_Q[\rhoout]=N^2(\partial_\theta\phi_1)^2$, respectively. Indeed,
\begin{equation}
    C_1 =\abs{p \partial_\theta \phi_0 + (1-p) \partial_\theta \phi_1}^2 \leq \max \left\{ (\partial_\theta \phi_0)^2, (\partial_\theta \phi_1)^2 \right\}.
\end{equation}

\subsubsection{Extended channel QFI when $\hat{\sigma}_\beta = \hat{\id}$ or $\hat{\sigma}_\beta = \hat{\sigma_\alpha}$}

We focus on the case $\hat{\sigma}_\beta =\hat{\sigma}_\alpha$; the case $\hat{\sigma}_\beta=\hat{\id}$ can be treated analogously and leads to similar conclusions.
\begin{align}
\hat{T}
&= \cos\frac{\phi_0}{2}\cos\frac{\phi_1}{2}\hat{\sigma}_\alpha
+\sin\frac{\phi_0}{2}\sin\frac{\phi_1}{2}\hat{\sigma}_\alpha \notag +i\left(\cos\frac{\phi_0}{2}\sin\frac{\phi_1}{2}
-\sin\frac{\phi_0}{2}\cos\frac{\phi_1}{2}\right)\hat{\id} = \cos\frac{\phi_-}{2}\hat{\sigma}_\alpha
-i\sin\frac{\phi_-}{2}\hat{\id}.
\end{align}

Thus in this case, operator $\hat B_{\tilde{\mathcal K}}$ lies within the span of $\hat{\id}$ and $\hat{\sigma}_\alpha$
\begin{align}
\hat B_{\tilde{\mathcal K}}
={}&
\left[
\frac{p\partial_\theta\phi_0+(1-p)\partial_\theta\phi_1}{2}
+
2\sqrt{p(1-p)}\cos\frac{\phi_-}{2}\Re(h_{01})
\right]\hat{\sigma}_\alpha \notag\\
&+
\left[
p\,h_{00}+(1-p)h_{11}
+
2\sqrt{p(1-p)}\sin\frac{\phi_-}{2}\Im(h_{01})
\right]\hat{\id}.
\end{align}
We can choose $h_{01}$ to cancel the first two terms, which involve $\hat{\sigma}_\alpha$. Then, we can then choose $h_{00}$ and $h_{11}$ to cancel the last term as well. This shows that HS of the QFI cannot be attained when $\hat{\sigma}_\beta =\hat{\sigma}_\alpha$. Similarly, condition \eq{eq:Bk_our_cond} is not satisfied: when $\hat{\sigma}_\beta = \hat{\sigma}_\alpha$, the operator $\hat{T}$ is a linear combination of $\hat{\id}$ and $\hat{\sigma}_\alpha$, and therefore $\hat{B}_{\mathcal{K}}$ belongs to their span on the right-hand side of \eq{eq:Bk_our_cond}.
The only exception occurs when $\phi_-$ takes the specific values for which the channel in Eq.~\eqref{eq:sq_channel_supp} becomes unitary. We emphasize that the existence of a Kraus representation for which $\hat{B}_{\tilde{\mathcal{K}}}=0$ does not, by itself, forbid superlinear growth of the QFI for finite $N$. Indeed, the Kraus representation that minimizes the extended channel QFI at relatively small $N$ need not be one for which $\hat{B}_{\tilde{\mathcal{K}}}=0$.

\section{QFI with non-unitary encoding }

We now calculate the QFI of the final $N$-qubit state obtained by applying the Kraus operators in Eq.~\eqref{eq:N_qubits_kraus_ops} to the input state in Eq.~\eqref{eq:input_state_supp}.

\subsection{QFI for a two-level quantum system}

Here we derive the Quantum Fisher Information (QFI) for a two-dimensional state of the form
\begin{equation}
    \hat{\rho}_2 = \frac{1}{2} 
    \begin{pmatrix}
        1 & c(\theta) \\
        c^*(\theta) & 1
    \end{pmatrix},
    \label{eq:ref_2dim_state}
\end{equation}
which will be useful for the remainder of this discussion. First, we recall the expression of the QFI in terms of the spectral decomposition of the encoded state $\hat \rho = \sum_j \mu_j \ketbra{\mu_j}{\mu_j}$~\cite{paris2009}:
\begin{equation}
    \mathcal{F}_Q[\hat \rho] = \sum_j \frac{(\partial_\theta \mu_j)^2}{\mu_j} + 2 \sum_{\substack{j, k \: :\\ \mu_j + \mu_k >0}}  \frac{(\mu_j - \mu_k)^2}{\mu_j + \mu_k} \abs{\braket{\partial_\theta \mu_j | \mu_k}}^2,
    \label{eq:qfi_spectral}
\end{equation}
where the two contributions to the QFI, which arise from the $\theta$-dependence of the eigenvalues and eigenvectors of $\hat\rho$, can be identified separately. Here, we have defined $\ket{\partial_\theta \mu_\pm}:= \partial_\theta \ket{\mu_\pm}$.

To calculate the QFI of the state $\hat{\rho}_2$, defined in Eq.~\eqref{eq:ref_2dim_state}, we first diagonalize it and find its eigenvalues $\mu_\pm$ and eigenvectors $\ket{\mu_\pm}$: 
\begin{equation}
    \mu_\pm = \frac{1 \pm \abs{c}}{2},
    \qquad
    \ket{\mu_\pm} = \frac{1}{\sqrt{2}} \left(\pm\frac{c}{\abs{c}}, 1 \right). 
    \label{eq:rho_theta_block_eigensystem}
\end{equation}
Hence, the expression in \eq{eq:qfi_spectral} becomes
\begin{equation}
    \mathcal{F}_Q [\hat{\rho}_2] = \frac{\left( \partial_\theta \mu_+ \right)^2}{\mu_+}  + \frac{\left( \partial_\theta \mu_- \right)^2}{\mu_-} + 4 \frac{(\mu_+ - \mu_-)^2}{\mu_+ + \mu_-} \abs{\left\langle\mu_-  |  \partial_\theta \mu_+ \right\rangle}^{2}. 
\end{equation}
Calculating the derivatives
\begin{align}
    \partial_\theta \mu_\pm = \pm \frac{1}{2} \partial_\theta \abs{c},
    \qquad
    \ket{\partial_\theta \mu_\pm} = \pm \frac{1}{\sqrt{2}} \left( \frac{\partial_\theta c \, \abs{c} - c \, \partial_\theta \abs{c}}{\abs{c}^2}, 0 \right),
\end{align}
and using $\mu_+ - \mu_- = \abs{c}$ and $\mu_+ + \mu_- = 1$, we obtain:
\begin{equation}\label{eq:QFI_rho_2}
    \mathcal{F}_Q[\hat{\rho}_2] = \frac{(\partial_\theta \abs{c})^2}{1 - \abs{c}^2} + \frac{\abs{\partial_\theta c \, \abs{c} - c \, \partial_\theta \abs{c}}^2}{\abs{c}^2}.
\end{equation}
We can conveniently rewrite the quantity at the numerator of the second term in Eq.~\eqref{eq:QFI_rho_2} as
\begin{align}
    \abs{\partial_\theta c \, \abs{c} - c \, \partial_\theta \abs{c}}^2
    &= \abs{c}^2 \left[\abs{\partial_\theta c}^2 + (\partial_\theta \abs{c})^2 \right] - \frac{1}{2} \left( \partial_\theta
     \abs{c}^2\right)^{2}.
\end{align}
Then, by writing $\partial_\theta \abs{c}^2 = 2 \abs{c} \partial_\theta \abs{c}$, we finally get:
\begin{equation}
    \mathcal{F}_Q [\hat \rho_2] =
    \frac{(\partial_\theta \abs{c})^2}{1 - \abs{c}^2}  + \abs{\partial_\theta c}^2 - (\partial_\theta \abs{c})^2 = 
    \frac{\abs{c}^2 (\partial_\theta \abs{c})^2}{1 - \abs{c}^2} + \abs{\partial_\theta c}^2 
    = \frac{1}{4} \frac{\left(\partial_\theta \abs{c}^2 \right)^2}{1 - \abs{c}^2} + \abs{\partial_\theta c}^2.
    \label{eq:2_dim_qfi}
\end{equation}
This expression agrees with the general formula derived in \cite{zhong2013} for a two-dimensional state of the form in Eq.~\eqref{eq:ref_2dim_state}.

\subsection{QFI when $\hat{\sigma}_\beta \neq \hat{\id}$ and $\hat{\sigma}_\beta \neq \hat{ \sigma}_\alpha$}

We first derive an upper bound on the QFI based on its convexity, namely we evaluate
\begin{equation}
    \widetilde{\mathcal{F}_Q} [\rhoout] :=  \sum_{n=0}^N \omega_n \sum_{a \: : \: \abs{a} = n}  \mathcal{F}_Q (\hat \rho_a) \geq \mathcal{F}_Q [\rhoout].
    \label{eq:upper_bound_tilde}
\end{equation}
Since $\hat{\rho}_a$ is pure, its QFI can be calculated as $\mathcal{F}_Q (\ketbra{\psi_a}{\psi_a}) = 4 [ \braket{\partial_\theta \psi_a | \partial_\theta \psi_a} - \abs{\braket{\partial_\theta \psi_a | \psi_a}}^2 ]$, then
\begin{equation}
    \mathcal{F}_Q (\hat \rho_a) = 4 \left[ \frac{1}{2} \left(\partial_\theta \varphi_{\abs{a}}\right)^2 - \frac{1}{4} \left(\partial_\theta \varphi_{\abs{a}}\right)^2 \right] = \left(\partial_\theta \varphi_{\abs{a}}\right)^2
\end{equation}
so the contribution to the total QFI depends only on $\abs{a}$. The dependence of the QFI on the Hamming weight $|a|$, rather than on the specific binary representation of $a$, reflects the invariance of the output state under qubit permutations. This symmetry originates from the input state and is preserved by the encoding channel. The number of $N$-bit strings with Hamming weight $n$ is given by the binomial coefficient. Hence,
\begin{equation}
    \widetilde{\mathcal{F}_Q} [\rhoout] = \sum_{n =0}^N \binom{N}{n} p^{N-n} (1-p)^n \left(\partial_\theta \varphi_n \right)^2.
    \label{eq:qfi_final_implicit_sum}
\end{equation}
Since $\partial_\theta \varphi_n = \partial_\theta [(N-n)\phi_0 + \phi_1] = N \partial_\theta \phi_0 + n \partial_\theta \phi_-$, the quantity $\widetilde{\mathcal{F}_Q} [\rhoout]$ can be expressed in terms of the first two moments of binomial distribution with probability $p$:
\begin{align}
    \braket{n}  = N (1-p), 
    \qquad
    \braket{n^2} = \var{n} + \braket{n}^2 = N (1-p) p + N^2 (1-p)^2.
\end{align}
This allows to obtain the final equation
\begin{align}
    \widetilde{\mathcal{F}_Q} [\rhoout]  &=  N^2 \left( \partial_\theta \phi_0 \right)^2  +  \langle n^2 \rangle \left( \partial_\theta \phi_- \right)^2  + 2 N \langle n \rangle  \partial_\theta \phi_0 \partial_\theta \phi_- = \left[ p \partial_\theta \phi_0 + (1-p) \partial_\theta \phi_1  \right]^2 N^2 + p (1-p) \left( \partial_\theta \phi_- \right)^2 N \notag\\
    &= C_1 N^2 + C_2 N.
\end{align}
So, this upper bound coincides with the extended channel QFI in \eq{eq:ext_channel_qfi}. This shows that both the extended channel QFI and the upper bound defined in Eq.~\eqref{eq:upper_bound_tilde} characterize the maximum achievable precision in estimating $\theta$ using a non-adaptive parallel strategy. Unlike the QFI $\mathcal{F}_Q[\rhoout]$, neither is affected by interference between the different vectors $\{ \ket{\psi_a} \}_a$.

A sufficient condition for the convexity bound on the QFI of a mixed state to be saturated is that the state can be decomposed into a mixture of states with mutually orthogonal supports. We use this approach to calculate the exact value of the QFI.
We observe that the the output state in \eq{eq:rho_out_beta_neq_alpha_short} can be written as
\begin{align}
    \rhoout &= \sum_{a =0}^{2^{N-1}-1} \omega_{\abs{a}} \hat \rho_a + \sum_{a=2^{N-1}}^{2^{N}-1} \omega_{\abs{a}} \hat \rho_a = \sum_{a =0}^{2^{N-1}-1} \left( \omega_{\abs{a}}   \hat \rho_a + \omega_{N-\abs{a}} \hat \rho_{\bar{a}} \right)   = \bigoplus_{a =0}^{2^{N-1}-1} \Omega_{\abs{a}} \hat \xi_a
    \label{eq:rho_thehta_dicìrect_sum}
\end{align}
where
\begin{align}
    \Omega_{\abs{a}} &= \omega_{\abs{a}} + \omega_{N - \abs{a}}, \\
    \hat \xi_a &= \frac{1}{\Omega_{\abs{a}}} \left( \omega_{\abs{a}}   \hat{\rho}_a + \omega_{N-\abs{a}} \hat{\rho}_{\bar{a}} \right) = \frac{1}{2} 
    \begin{pmatrix}
        1 & \frac{g^{\abs{a}}\omega_{\abs{a}} e^{i \varphi_{\abs{a}}} + g^{N-\abs{a}}\omega_{N - \abs{a}} e^{- i \varphi_{N-\abs{a}}}}{\Omega_{\abs{a}}} \\
        \frac{g^{\abs{a}} \omega_{\abs{a}} e^{-i \varphi_{\abs{a}}} + g^{N-\abs{a}}\omega_{N - \abs{a}} e^{i \varphi_{N-\abs{a}}}}{\Omega_{\abs{a}}} & 1
    \end{pmatrix},
    \label{eq:xi_a}
\end{align}
in which the matrix in \eq{eq:xi_a} is written in $ \{ \ket{a}, \ket{\bar{a}} \}$ basis.
Note that we have used $\omega_{|\bar{a}|}=\omega_{N-|a|}$, and the sum can be expressed as a direct sum since 
\begin{equation}
    \forall \: a \neq b \in \{0, 2^{N-1}-1 \}, \quad \bra{b} \hat \xi_a \ket{b} = 0.
\end{equation}
Therefore, each operator $\hat{\rho}_a$ acts only within a subspace $\mathcal{H}_a := \Span\{ \ket{a}, \ket{\bar{a}} \}$ of $\mathcal{H}$, and the collection of these subspaces forms a partition of $\mathcal{H}$.
We assume $p \neq 0,1$, so that $\Omega_n \neq 0$ for every value of $n$. Furthermore, we exclude them because the extremal values of $p$ result in unitary encoding. Let us define
\begin{equation}
    \widetilde{\omega}_n :=  \frac{g^{\abs{a}}\omega_n e^{i \varphi_n} + g^{N-\abs{a}}\omega_{N - n} e^{- i \varphi_{N-n}}}{\Omega_n},
    \label{eq:omega_n_tilde}
\end{equation}
so that $\hat{\xi}_a = (1/2)(\ketbra{a}{a} + \ketbra{\bar{a}}{\bar{a}} + \widetilde{\omega}_{\abs{a}} \ketbra{a}{\bar{a}} + \widetilde{\omega}_{\abs{a}}^* \ketbra{\bar{a}}{a})$. Let us indicate with $n$ the Hamming weight $\abs{a}$.
Now, we can substitute
\begin{align}
    \abs{\partial_\theta \widetilde{\omega}_n}^2 &= \frac{1}{\Omega_n^2} \left[ \omega_n^2 (\partial_\theta \varphi_n)^2 + \omega_{N-n}^2 (\partial_\theta \varphi_{N-n})^2 - 2 g^N\omega_n \omega_{N-n} \cos{(\varphi_n + \varphi_{N-n})} \partial_\theta \varphi_{n} \partial_\theta \varphi_{N-n} \right], \\
    \abs{\widetilde{\omega}_n}^2 &= \frac{1}{\Omega_n^2}[\omega_n^2 + \omega_{N-n}^2 + 2 g^N\omega_n \omega_{N-n} \cos{(\varphi_n + \varphi_{N-n})}] = 1 - 2 \frac{\omega_n \omega_{N-n}}{\Omega_n^2} [1 - g^N\cos{(\varphi_n + \varphi_{N-n})}] \notag \\
    &=  \frac{1}{\Omega_n^2}\left[ (\omega_n \varphi_n + \omega_{N-n} \varphi_{N-n})^2 - 2 \omega_n \omega_{N-n} \partial_\theta \varphi_n \partial_\theta \varphi_{N-n} (1 + g^N \cos(\varphi_n + \varphi_{N-n}))\right],\\
    \partial_\theta \abs{\widetilde{\omega}_n}^2 &= - 2g^N\frac{\omega_n \omega_{N-n}}{\Omega_n^2} \sin{(\varphi_n + \varphi_{N-n})} \partial_\theta (\varphi_n + \varphi_{N-n}),
\end{align}
into \eq{eq:2_dim_qfi}. One obtains
\begin{align}
    \mathcal{F}_Q (\hat \xi_a) & = \frac{1}{2} \frac{\omega_n \omega_{N-n}}{\Omega_n^2} \frac{\sin^2(\varphi_n + \varphi_{N-n})}{1 - g^N\cos{(\varphi_n + \varphi_{N-n})}} \left[ \partial_\theta (\varphi_n + \varphi_{N-n}) \right]^2 + \notag \\
     & \hspace{2cm}+ \frac{1}{\Omega_n^2}( \omega_n \partial_\theta \varphi_n + \omega_{N-n} \partial_\theta \varphi_{N-n})^2 - 2 \frac{\omega_n \omega_{N-n}}{\Omega_n^2} [1 + g^N\cos (\varphi_n + \varphi_{N-n})] \partial_\theta \varphi_{n}  \partial_\theta \varphi_{N-n}  \notag \\
     &= \frac{1}{\Omega_n^2}( \omega_n \partial_\theta \varphi_n + \omega_{N-n} \partial_\theta \varphi_{N-n})^2 + \frac{1}{2} \frac{\omega_n \omega_{N-n}}{\Omega_n^2} [1 + g^N\cos (\varphi_n + \varphi_{N-n})] [\partial_\theta (\varphi_n - \varphi_{N-n})]^2
\end{align}
This is the contribution to the QFI due to the operator $\hat \rho_a$ acting non trivially only on $\mathcal{H}_a$. 
$\mathcal{F}_Q[\hat \xi_a]$ depends only on the Hamming weight $n = \abs{a}$ of the string $a$, again due to the symmetry under qubit exchange.
Now we are ready to evaluate the final QFI. Due to the observation above, from \eq{eq:rho_thehta_dicìrect_sum} we have
\begin{equation}
    \mathcal{F}_Q [\rhoout] = \mathcal{F}_Q \left(  \bigoplus_{a =0}^{2^{N-1}-1} \Omega_{\abs{a}} \hat \xi_a \right) = \sum_{a =0}^{2^{N-1}-1} \Omega_{\abs{a}} \mathcal{F}_Q [\hat \xi_a] =  \sum_{n =0}^{N-1} \Omega_n \sum_{a : \abs{a} = n}  \mathcal{F}_Q [\hat \xi_a] = \sum_{n =0}^{N-1} \binom{N-1}{n} \Omega_n \mathcal{F}_Q^{(n)}, 
\end{equation}
where we indicate $\mathcal{F}_Q^{(n)} := \mathcal{F}_Q[\hat{\xi}_{a: \abs{a}=n}]$.
Hence
\begin{align}
    \mathcal{F}_Q [\rhoout] =& \sum_{n=0}^{N-1} \binom{N-1}{n} \bigg\{ \frac{\omega_n^2}{\Omega_n}(\partial_\theta \varphi_n )^2 + \frac{\omega_{N-n}^2}{\Omega_n}(\partial_\theta \varphi_{N-n} )^2 + 2 \frac{\omega_n \omega_{N-n}}{\Omega_n} \partial_\theta \varphi_n \partial_\theta \varphi_{N-n}   \notag \\
    &+ \frac{1}{2} \frac{\omega_n \omega_{N-n}}{\Omega_n} \left[ (\partial_\theta \varphi_n)^2 + (\partial_\theta \varphi_{N-n})^2 - 2 \partial_\theta \varphi_n \partial_\theta \varphi_{N-n} \right] + \frac{g^N}{2} \cos (\varphi_n + \varphi_{N-n}) \frac{\omega_n \omega_{N-n}}{\Omega_n} [\partial_\theta (\varphi_n - \varphi_{N-n})]^2 \bigg\}  \notag\\
    =& \sum_{n=0}^{N-1} \binom{N-1}{n} \bigg[ \frac{1}{\Omega_n} \left( \omega_n^2 + \frac{\omega_n \omega_{N-n}}{2} \right)(\partial_\theta \varphi_{n} )^2 +  \frac{1}{\Omega_n} \left( \omega_{N-n}^2 + \frac{\omega_n \omega_{N-n}}{2} \right) (\partial_\theta \varphi_{N-n} )^2 \bigg]  \notag \\
    &+ \sum_{n=0}^{N-1} \binom{N-1}{n} \frac{\omega_n \omega_{N-n}}{\Omega_n} \partial_\theta \varphi_n \partial_\theta \varphi_{N-n} + \frac{g^N}{2} \cos (\varphi_n + \varphi_{N-n})  \sum_{n=0}^{N-1} \binom{N-1}{n}\frac{\omega_n \omega_{N-n}}{\Omega_n} [\partial_\theta (\varphi_n - \varphi_{N-n})]^2.
\end{align}
By observing that
\begin{equation}
    \frac{1}{\Omega_n} \left( \omega_n^2 + \frac{\omega_n \omega_{N-n}}{2} \right) = \omega_n - \frac{1}{2} \frac{\omega_n \omega_{N-n}}{\Omega_n}, 
    \qquad
    \frac{1}{\Omega_n} \left( \omega_{N-n}^2 + \frac{\omega_n \omega_{N-n}}{2} \right) = \omega_{N-n} - \frac{1}{2} \frac{\omega_n \omega_{N-n}}{\Omega_n},
\end{equation}
we obtain
\begin{align}
    \mathcal{F}_Q [\rhoout] &= \sum_{n=0}^{N-1} \binom{N-1}{n} \left[ \omega_n (\partial_\theta \varphi_{n} )^2 + \omega_{N-n} (\partial_\theta \varphi_{N-n} )^2 \right]   \notag \\
    & \hspace{2cm}- \frac{1}{2} \sum_{n=0}^{N-1} \binom{N-1}{n} \frac{\omega_n \omega_{N-n}}{\Omega_n}\left[ (\partial_\theta \varphi_{n} )^2 + (\partial_\theta \varphi_{N-n})^2 - 2 \partial_\theta \varphi_n \partial_\theta \varphi_{N-n}  \right]  \notag \\
    & \hspace{4cm} + \frac{g^N}{2} \cos (\varphi_n + \varphi_{N-n})  \sum_{n=0}^{N-1} \binom{N-1}{n}\frac{\omega_n \omega_{N-n}}{\Omega_n} [\partial_\theta (\varphi_n - \varphi_{N-n})]^2  \notag \\
    &=  \sum_{n=0}^{N-1} \binom{N-1}{n} \left[ \omega_n (\partial_\theta \varphi_{n} )^2 + \omega_{N-n} (\partial_\theta \varphi_{N-n} )^2 \right] \notag \\& \hspace{2cm} - \frac{1 - g^N \cos{(\varphi_n + \varphi_{N-n})}}{2}  \sum_{n=0}^{N-1} \binom{N-1}{n}\frac{\omega_n \omega_{N-n}}{\Omega_n} [\partial_\theta (\varphi_n - \varphi_{N-n})]^2.
    \label{eq:almost_final_qfi_beta_neq_alpha}
\end{align}
The first term in \eq{eq:almost_final_qfi_beta_neq_alpha} can be simplifies as
\begin{align}
    \sum_{n=0}^{N-1} \binom{N-1}{n} \left[ \omega_n (\partial_\theta \varphi_{n} )^2 + \omega_{N-n} (\partial_\theta \varphi_{N-n} )^2 \right] & = \sum_{n=0}^{N-1} \binom{N-1}{n}  \omega_n (\partial_\theta \varphi_{n} )^2 + \sum_{k=N}^{1} \binom{N-1}{N-k}  \omega_k (\partial_\theta \varphi_{n} )^2 \notag \\
    & \hspace{-3cm}= \omega_0 (\partial_\theta \varphi_{0} )^2 + \omega_N (\partial_\theta \varphi_{N} )^2 + \sum_{n=1}^{N-1} \left[ \binom{N-1}{n} + \binom{N-1}{N-n} \right] \omega_n (\partial_\theta \varphi_{n} )^2 \notag \\
    & \hspace{-3cm} = \sum_{n=0}^N \binom{N}{n} \omega_n (\partial_\theta \varphi_{n} )^2,
\end{align}
where we used Pascal's identity $\binom{N-1}{n} + \binom{N-1}{N-n} = \binom{N}{n}$. Similar manipulations
allow to rewrite also the second term of \eq{eq:almost_final_qfi_beta_neq_alpha}: by observing that $\varphi_n + \varphi_{N-n} = N \phi_+$ and $\varphi_n - \varphi_{N-n} = (N-2n)\phi_-$, one has
\begin{align}
\frac{1 - g^N \cos{(\varphi_n + \varphi_{N-n})}}{2}  &\sum_{n=0}^{N-1} \binom{N-1}  {n}\frac{\omega_n \omega_{N-n}}{\Omega_n} [\partial_\theta (\varphi_n - \varphi_{N-n})]^2 
= \notag\\
&= \frac{1 - g^N \cos{(N \phi_+)}}{2}
(\partial_\theta \phi_-)^2\sum_{n=0}^{N} \binom{N}{n}\,
\frac{\omega_n \,\omega_{N-n}}{\Omega_n}
(N -2n)^2.
\end{align}
Therefore, the QFI is
\begin{equation}
    \mathcal{F}_Q [\rhoout] = \sum_{n=0}^N \binom{N}{n} \omega_n (\partial_\theta \varphi_{n} )^2 - \frac{1 - g^N \cos{(N \phi_+)}}{2}
(\partial_\theta \phi_-)^2\sum_{n=0}^{N} \binom{N}{n}\,
\frac{\omega_n \,\omega_{N-n}}{\Omega_n}
(N -2n)^2
\end{equation}

The first term is exactly the upper bound in \eq{eq:qfi_final_implicit_sum}, which coincides with the QFI extended channel. Instead, the second term is always non-positive and quantifies the loss of information about $\theta$ due to interference between the pairs of complementary states $\{\ket{\psi_a},\ket{\psi_{\bar{a}}}\}_a$. By defining
 \begin{equation}
     f(\phi) := \frac{1 - g^N \cos(N \phi)}{2}
 \end{equation}
and
\begin{equation}
  S := \frac{p^N (1-p)^N}{2}\sum_{n=0}^{N} \binom{N}{n}\frac{(N - 2n)^2}{\omega_n + \omega_{N-n}} ,
  \label{eq:S}
\end{equation}
the final expression of the QFI is
 \begin{equation}
    \mathcal{F}_Q[\rhoout]  =  \ExtQfiLambda - (\partial_\theta\phi_-)^2 f(\phi_+)S.
    \label{eq:exact_qfi}
\end{equation}

As shown in the Appendix, $S>0$ scales at most linearly with $N$ and, in particular, vanishes as in the large-$N$ limit unless $p=1/2$. Furthermore, since $0\leq f(\phi_+)\leq1$, if $\mathcal{F}_Q^{\rm \: ext} [\Lambda_\theta^{\otimes N}]$ scales quadratically with $N$, then $\mathcal{F}_Q [\rhoout]$ exhibits the same scaling.

\begin{figure}[t]
    \centering
    \subfloat[$\phi_0 = \theta$, $\phi_1 = -0.7 \theta$, $p=0.5$]{%
    \includegraphics[width=0.32\textwidth]{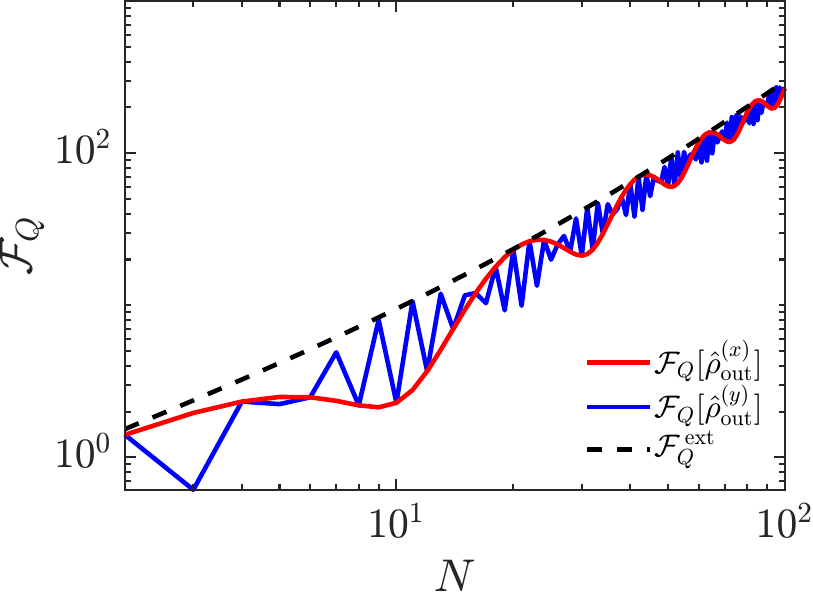}
        \label{fig:first}
    }
    \subfloat[$\phi_0 = \phi_1 = \theta$]{\includegraphics[width=0.32
    \textwidth]{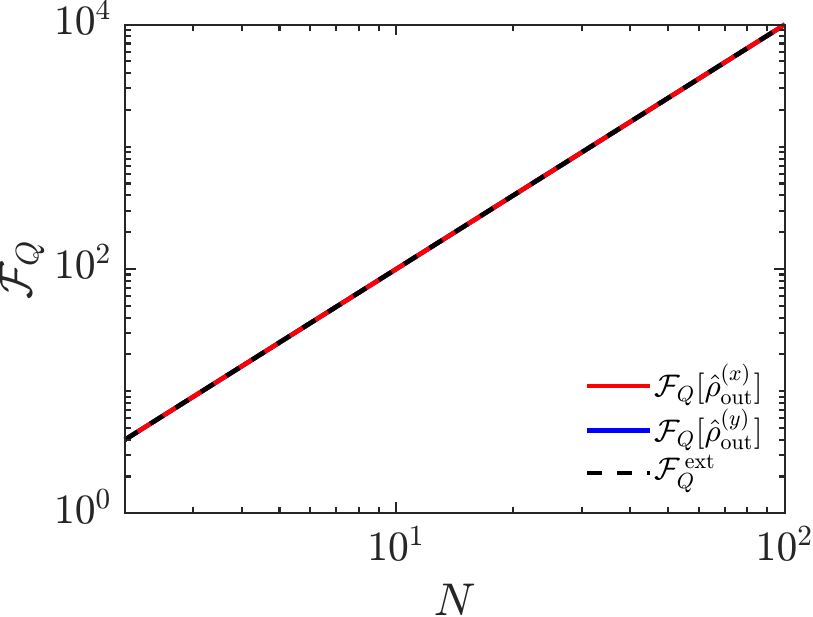}
        \label{fig:second}
    }
    \subfloat[$\phi_0 = \theta + 0.9 \theta^2$, $\phi_1 = -0.7 \theta - \theta^2$, $p=0.54$]{\includegraphics[width=0.32
    \textwidth]{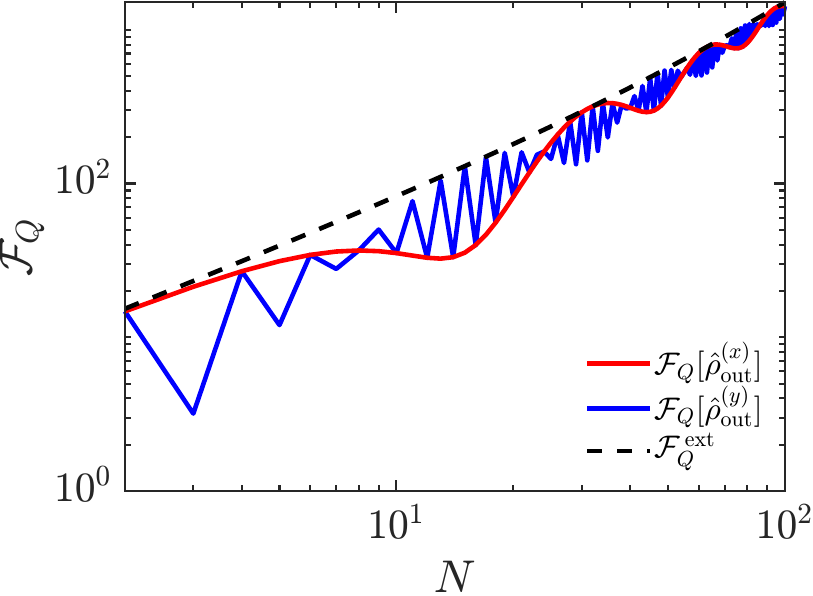}
        \label{fig:third}
    }
    \caption{
    In panels (a)-(c), we compare the QFIs $\mathcal{F}_Q[\rhoout^{(x)}]$ ($\hat\sigma_\beta=\hat\sigma_x$), red solid curves, and $\mathcal{F}_Q[\rhoout^{(y)}]$ ($\hat\sigma_\beta=\hat\sigma_y$), blue solid curves, with the extended channel QFI $\mathcal{F}_Q^{\rm ext}$ (black dashed lines). We set $\hat\sigma_{\alpha}=\hat\sigma_{z}$ and $\theta=1$. In the panels, three different parameter sets are represented, which differ from the way $\phi_0, \phi_1$ depend on $\theta$. In particular, in panel (b) we plot the equivalence of the QFIs with the extended channel QFI, which is obtained when $\phi_0=\phi_1$. Instead, in panels (a) and (c), both the QFIs $\mathcal{F}_Q[\rhoout^{(x)}]$ and $\mathcal{F}_Q[\rhoout^{(y)}]$ tend asymptotically to the extended channel QFI in the $N$-large limit, while they exhibit an oscillatory behavior saturating the extended channel QFI for some finite $N$. 
    }
    \label{fig:sm_fig_1}
\end{figure}

It is interesting to determine when $\mathcal{F}_Q [\rhoout]$ saturates the extended channel QFI, i.e., when the second term in Eq.~\eqref{eq:exact_qfi} vanishes. This occurs if at least one of the conditions $\partial_\theta\phi_-=0$ or $ f(\phi_+)=0$ is satisfied. The latter depends on the squared modulus of the overlap between the complementary states $\ket{\psi_a}$ and $\ket{\psi_{\bar{a}}}$, as discussed in the Appendix. 
The former condition, on the other hand, implies that the two Kraus operators evolves the state with the same angular speed $(\partial_\theta \phi_0 = \partial_\theta \phi_1)$.
Notably, when $\partial_\theta \phi_- = 0$, the derivatives of the accumulated phases $\varphi_{\abs{a}}$ are independent of the Hamming weights $\abs{a}$ and are proportional to $N$, as $\partial_\theta \varphi_n = N \partial_\theta \phi_0 - n \partial_\theta \phi_-$. This behavior takes place also for a unitary encoding~\cite{quantum_metrology_giovannetti}.  Consistently, the QFI of the global state is exactly $\mathcal{F}_Q[\rhoout]=N^2(\partial_\theta \phi_0)^2$. 
The behavior of the QFI with $N$ for three relevant parameter sets is depicted in Fig.~\ref{fig:sm_fig_1}.

\subsection{QFI when $\hat{\sigma}_\beta = \hat{\id}$ or $\hat{\sigma}_\beta = \hat{\sigma}_\alpha$}

For these choices of $\hat{\sigma}_\beta$, the output state in Eq.~\eqref{eq:rhoout_beta_equal_alpha} is supported on the two-dimensional subspace $\Span\{\ket{+_\alpha^{(N)}},\ket{-_\alpha^{(N)}}\}$. Consequently, the formula in Eq.~\eqref{eq:2_dim_qfi} can be applied directly to calculate the QFI. Substituting the relevant expressions yields
\begin{equation}
    \mathcal{F}_Q[\rhoout] = \frac{1}{4} \frac{\left(\partial_\theta \abs{Z}^{2N}\right)^2}{1 - \abs{Z}^{2N}} + \abs{\partial_\theta Z^N}^2.
\end{equation}
Here, we consider $|Z|<1$, which implies $\phi_-\neq \arccos g + 2k \pi$ and ensures that the encoding channel is non-unitary.
By defining $\chi := {\rm arg} Z$, one can evaluate
\begin{equation}
\begin{cases}
    \partial_\theta \abs{Z}^{2N} = 2N \abs{Z}^{2N-1} \partial_\theta \abs{Z}, 
    \\
    \abs{\partial_\theta Z^N}^2 = N^2 \abs{Z}^{2(N-1)} \abs{\partial_\theta Z}^2,
\end{cases}
    \qquad
    \abs{\partial_\theta Z}^2 = \left( \partial_\theta \abs{Z} \right)^2 + \abs{Z} \left( \partial_\theta \chi \right)^2.
\end{equation}
Therefore, the QFI can be expressed in terms of the modulus and phase of the complex number $Z$ as follows:
\begin{align}
    \mathcal{F}_Q[\rhoout] &= N^2 \abs{Z}^{2N} \left[ \frac{\abs{Z}^{2(N-1)} \left( \partial_\theta \abs{Z} \right)^2}{1 - \abs{Z}^{2N}} + \frac{\abs{\partial_\theta Z}^2}{\abs{Z}^2} \right] = N^2 \abs{Z}^{2N} \left[ \frac{\left( \partial_\theta \abs{Z} \right)^2}{\abs{Z}^2 \left(1 - \abs{Z}^{2N} \right)} + \left( \partial_\theta \chi \right)^2\right]
    \label{eq:final_qfi_beta_equal_alpha}
\end{align}
The expression for $\chi$ can be directly deduced from Eq.\eqref{eq:Z_def} as
\begin{equation}
        \chi = \arctan \frac{p \sin \phi_0 + (1-p)\sin\phi_1}{p \cos \phi_0 + (1-p)\cos\phi_1},
    \end{equation}
and its derivative results in
\begin{equation}
        \partial_\theta \chi = \frac{p^2 \partial_\theta \phi_0 + (1-p)^2 \partial_\theta \phi_1 + p(1-p) \partial_\theta ( \phi_0 +\phi_1) \cos(\phi_0 - \phi_1)}{p^2 + (1-p)^2 + 2p(1-p)  \cos(\phi_0 - \phi_1)},
    \end{equation}
which does not scale with $N$.
Therefore, $\mathcal{F}_Q[\rhoout]$ vanishes as in the large-$N$ limit due to the exponential term $\abs{Z}^{2N}$. However, Eq.~\eqref{eq:final_qfi_beta_equal_alpha} can exhibit superlinear scaling over a finite range of $N$, providing an advantage over the SNS in this regime; see Fig.~4 in the Appendix.

\section{Local measurement strategy}

In this section, we calculate the Fisher Information (FI) achievable by locally measuring the observable
\begin{equation}
    \hat{P}:=\ketbra{-_\alpha}{+_\alpha} + \ketbra{+_\alpha}{-_\alpha}
    \label{eq:parity_op}
\end{equation}
on each individual qubit of the output state, Eqs.~(\ref{eq:final_state_supp}) and (\ref{eq:rhoout_beta_equal_alpha}). 
Let $\{\hat{\Pi}_x \}$ be the projectors onto the eigenbasis of $\hat{P}^{\otimes N}$. They can be represented as $\hat{\Pi}_x = \widetilde{\ket{x}}\!\widetilde{\bra{x}}$, where
\begin{equation}
    \widetilde{\ket{x}} = \bigotimes_{j=1}^N \widetilde{\ket{x_j}}, 
    \qquad
    \widetilde{\ket{x_j}} =
    \begin{cases}
        \frac{\ket{+_\alpha} + \ket{-_\alpha}}{\sqrt{2}} \quad &\text{if }  x_j = 0, \\
        \frac{\ket{+_\alpha} - \ket{-_\alpha}}{\sqrt{2}} \quad &\text{if } x_j = 1.
    \end{cases}
\end{equation}
The definition of the FI for the the output state $\rhoout$ subjected to local measurements of $\hat{P}$ is then
\begin{equation}
    \mathcal{F}[\rhoout, \{ \hat{\Pi}_{x} \}] := 
\sum_{x=0}^{2^{N}-1} \frac{\left(\partial_\theta p_{x}(\theta)\right)^2}{p_{x}(\theta)} 
=
\sum_{x=0}^{2^{N}-1} \frac{\left(\partial_\theta \tr \left[\rhoout \hat{\Pi}_{x}\right]\right)^2}{\tr \left[\rhoout \hat{\Pi}_{x} \right]}
= 
\sum_{x=0}^{2^{N}-1} \frac{ \left( \partial_\theta \widetilde{\langle x |}  \rhoout \widetilde{| x \rangle} \right)^2} {\widetilde{\langle x |} \rhoout \widetilde{| x \rangle}}.
\label{eq:cfi_def}
\end{equation}

When $\hat{\sigma}_\beta \neq \hat{\sigma}_\alpha$ and $\hat{\sigma}_\beta \neq \hat{\id}$, the scalar product between $\ket{a_j}$ and $\widetilde{\ket{x_j}}$ takes a minus sign only if $a_j=x_j=1$: namely, $\widetilde{\langle x_j|} a_j\rangle = (-1)^{x_j a_j}/\sqrt{2}$. Thus, the scalar product between the $N$-qubit vectors $\ket{a}$ and $\widetilde{\ket{x}}$ depends on the product $x \cdot a = \sum_{j=1}^N x_j a_j$ as
\begin{equation}
    \widetilde{\langle x|} a\rangle = \prod_{j=1}^N \widetilde{\langle x_j|} a_j\rangle = \frac{1}{2^{N/2}}(-1)^{x \cdot a}.
    \label{eq:scalar_product_xtilde_a}
\end{equation}
We also note that $\widetilde{\langle x|} \bar{a} \rangle = (-1)^{\abs{x}} \widetilde{\langle x|} a \rangle$, since $x \cdot \bar{a} = \sum_j x_j (1-a_j) = \abs{x} - x \cdot a$. This allows us to evaluate the probability of measuring the outcome $x$ as
\begin{align}
    \widetilde{ \langle x |} \rhoout \widetilde{| x\rangle} &= \sum_a \frac{\omega_{\abs{a}}}{2} \left[ \widetilde{\langle x |} a\rangle^2 + \widetilde{\langle x |} \bar{a} \rangle^2 + g^{\abs{a}} e^{i \varphi_{\abs{a}}} \widetilde{ \langle x |} a\rangle \langle \bar{a} \widetilde{ |x \rangle} + g^{\abs{a}} e^{-i \varphi_{\abs{a}}} \widetilde{ \langle x |} \bar{a}\rangle \langle a \widetilde{ |x \rangle}  \right] \notag \\
    &= \frac{1}{2^N} \sum_a \omega_{\abs{a}} \left[ 1 + g^{\abs{a}}(-1)^{\abs{x}} \cos \varphi_{\abs{a}} \right] = \frac{1}{2^N} \left[ 1 + (-1)^{\abs{x}} \sum_{n=0}^N \binom{N}{n} \omega_n \, g^n \cos\varphi_n\right] \notag \\
    &= \frac{1}{2^N} \left[ 1 + (-1)^{\abs{x}} \Re (Z^N) \right],
\end{align}
where $\Re (Z^N) = \abs{Z}^N \cos (N\chi)$ with $Z$ defined in \eq{eq:Z_def}. 

The same result is valid also when $\hat{\sigma}_\beta=\hat{\sigma}_\alpha$ or $\hat{\sigma}_\beta=\hat{\id}$. In fact, by analogy with Eq.~\eqref{eq:scalar_product_xtilde_a}, one can immediately see that $\widetilde{\langle x |} +_\alpha^{(N)} \rangle = 2^{-N/2}$ and $\widetilde{\langle x |} -_\alpha^{(N)} \rangle = (-1)^{\: \abs{x}}2^{-N/2}$. Therefore, considering for $\rhoout$ the expression in Eq.~\eqref{eq:rhoout_beta_equal_alpha}, we obtain:
\begin{equation}
    \widetilde{ \langle x |} \rhoout \widetilde{| x\rangle} = \frac{1}{2} \left[ \frac{1}{2^N} + \frac{1}{2^N} + Z^N \frac{1}{2^N}(-1)^{\abs{x}} + (Z^*)^N \frac{1}{2^N}(-1)^{\abs{x}}  \right] = \frac{1}{2^N} \left[ 1 + (-1)^{\abs{x}} \Re (Z^N) \right].
\end{equation}

As a result, local measurement strategies are independent of the choice of $\hat{\sigma}_\beta$. Furthermore, the probability to record a given bit string $x$ as the outcome of the $N$ local measurements depends only on the parity of its Hamming weight. Therefore, we can assign the same probabilities $p_{\rm even}$ ($p_{\rm odd}$) to all the strings with $\abs{x}$ even (odd), with
\begin{equation}
    p_{\rm even} = \frac{1}{2^N} \left[ 1 + \abs{Z}^N \cos (N\chi)\right],
    \qquad
    p_{\rm odd} = \frac{1}{2^N} \left[ 1 - \abs{Z}^N \cos (N\chi) \right],
\end{equation}
and evaluate the FI associated to the local measurement of the $\hat{P}$ operator in Eq.~\eqref{eq:parity_op} as
\begin{align}
    \mathcal{F} \left[\rhoout, \{\hat \Pi_x \} \right] &= 2^{N-1} \frac{(\partial_\theta p_{\rm even})^2}{p_{\rm even}} + 2^{N-1} \frac{(\partial_\theta p_{\rm odd})^2}{p_{\rm odd}} \notag \\
    &= 2^{N-1} \left[ \frac{[\partial_\theta (\abs{Z}^N \cos(N \chi))]^2}{2^N(1 + \abs{Z}^N \cos^2(N \chi))} + \frac{[-\partial_\theta (\abs{Z}^N \cos(N \chi))]^2}{2^N(1 - \abs{Z}^N \cos^2(N \chi))} \right] \notag \\
    &= \frac{1}{2} \left[ N \abs{Z}^{N-1} \cos(N \chi) \partial_\theta \abs{Z} - \abs{Z}^N N \sin (N \chi) \partial_\theta \chi \right]^2 \left[ \frac{1}{1 + \abs{Z}^N \cos^2(N \chi)} +  \frac{1}{1 - \abs{Z}^N \cos^2(N \chi)}\right] \notag\\
    &= N^2 \abs{Z}^{2N} \frac{\left[\cos(N \chi) \partial_\theta \abs{Z} / \abs{Z} - \sin (N \chi) \partial_\theta \chi \right]^2}{1 - \abs{Z}^{2N} \cos(N \chi)}.
    \label{eq:fi_our_channel}
\end{align}
As explained in the previous section, $\partial_\theta \chi$ is independent of $N$. Therefore, for $|Z|<1$, the right-hand side of Eq.~\eqref{eq:fi_our_channel} vanishes in the lerge-$N$ limit. However, there are values of $Z$ for which a non-asymptotic, more-than-linear growth of the FI in $N$ can be observed, as shown in Fig.~4 in the Appendix.

\section{Unitary-noise decomposition}

In this section, we examine special cases of the non-unitary encoding described in Eq.~\eqref{eq:sq_channel_supp} for $\hat{\sigma}_\beta \neq \hat{\sigma}_\alpha$. In particular, we investigate when the non-unitary encoding can be decomposed into a sequence of two channels: a unitary channel encoding $\theta$ into the $N$-qubit state, and a $\theta$-independent noise channel.

First, consider the case $\partial_\theta \phi_+ = 0$, meaning $\phi_1(\theta) = -\phi_0(\theta) + \gamma$, with $\gamma$ being a $\theta$-independent constant.
The channel in \eq{eq:sq_channel_supp} evolves the single-qubit input state $\hat\rho$ as
\begin{equation}
    \Lambda_\theta[\hat\rho] = p \, e^{i \frac{\phi_0}{2} \hat{\sigma}_\alpha} \hat\rho \, e^{-i \frac{\phi_0}{2} \hat{\sigma}_\alpha} + (1-p) \hat{\sigma}_\beta e^{i \frac{\gamma}{2} \hat{\sigma}_\alpha} e^{-i \frac{\phi_0}{2} \hat{\sigma}_\alpha} \hat\rho \, e^{+i \frac{\phi_0}{2} \hat{\sigma}_\alpha} e^{-i \frac{\gamma}{2} \hat{\sigma}_\alpha} \hat{\sigma}_\beta
    = \left(\mathcal{U}_\alpha[\phi_0] \circ \mathcal{E}\right)[\hat\rho],
\end{equation}
where $\mathcal{U}_\alpha[\phi_0]$ denotes the unitary channel that encodes $\theta$ through the unitary operator $\hat{U}_\alpha[\phi_0]=\exp\left(i\phi_0\hat{\sigma}_\alpha/2\right)$, while $\mathcal{E}$ is a $\theta$-independent noise channel described by the Kraus operators
$\{\hat{E}_0,\hat{E}_1\}=\{\sqrt{p}\,\hat{\id},\sqrt{1-p}\,\hat{\sigma}_\beta\hat{U}_\alpha[\gamma]\}$. In the case $\partial_\theta \phi_+ = 0$, when applying the parallel strategy to $N$ qubits, the HS of the QFI disappears for $p=1/2$, since this value of $p$ causes the constant $C_1$ to vanish. In other words, applying the noise channel $\mathcal{E}$ with $p=1/2$ to the input state $\rhoin$ degrades its metrological usefulness for the subsequent unitary encoding $\mathcal{U}_\alpha[\phi_0]$, restricting the QFI to the SNS.

On the other hand, when $\partial_\theta \phi_- = 0$, meaning $\phi_1(\theta) = \phi_0(\theta) + \gamma$, the channel decomposition is the same as the previous case, but the order between the channels is reversed:
\begin{equation}
    \Lambda_\theta[\hat\rho] = p \, e^{i \frac{\phi_0}{2} \hat{\sigma}_\alpha} \hat\rho \, e^{-i \frac{\phi_0}{2} \hat{\sigma}_\alpha} + (1-p) \hat{\sigma}_\beta e^{i \frac{\gamma}{2} \hat{\sigma}_\alpha} e^{i \frac{\phi_0}{2} \hat{\sigma}_\alpha} \hat\rho \, e^{-i \frac{\phi_0}{2} \hat{\sigma}_\alpha} e^{-i \frac{\gamma}{2} \hat{\sigma}_\alpha} \hat{\sigma}_\beta 
    = \left(\mathcal{E} \circ \mathcal{U}_\alpha[\phi_0]\right)[\hat\rho].
    \label{eq:partial_phi_minus_zero}
\end{equation}
A simple circuit representation of these decompositions is shown in Fig.~3 in the main text. 

\subsection{(No) QFI degradation of due to noisy channel after unitary encoding}

We focus on the case $\partial_\theta \phi_-=0$, where the decomposition of the channel is given in Eq.~\eqref{eq:partial_phi_minus_zero}.
After the unitary encoding, the $N$-qubit state is
\begin{equation}
    \ket{\psi_\theta} := \hat{U}_\alpha^{\otimes N}[\phi_0(\theta)] \ket{\psi_{\rm in}} = \frac{1}{\sqrt{2}} \left( \ket{+_\alpha^{(N)}} + e^{i N \phi_0(\theta)}\ket{-_\alpha^{(N)}} \right),
\end{equation}
up to a global phase. The unitary encoding operator $\hat{U}_\alpha^{\otimes N}$ corresponds to the Hamiltonian 
\begin{equation}
    \hat{H} = \frac{1}{2}\sum_{j=1}^N \hat{\sigma}_\alpha^{(j)},
\end{equation}
where $\hat{\sigma}_\alpha^{(j)}$ is the $N$-qubit operator obtained as the tensor product of $\hat{\sigma}_\alpha$ acting on the $j$-th site and the identity operators on all sites except the $j$-th. The QFI of the state after the unitary evolution $\hat{U}_\alpha^{\otimes N}$ is calculated as 
\begin{equation}\label{eq:GP}
    \mathcal{F}_Q [\ket{\psi_\theta}] = 4 \left( \braket{\partial_\theta \psi_\theta | \partial_\theta \psi_\theta} - \abs{\braket{\partial_\theta \psi_\theta | \psi_\theta}}^2 \right) = 4 \left( N^2 \frac{(\partial_\theta \phi_0)^2}{2} - N^2 \frac{(\partial_\theta \phi_0)^2}{4}  \right) =  (\partial_\theta \phi_0)^2 N^2.
\end{equation}
After the unitary-encoding step, the noise channel $\mathcal{E}$ acts on the $N$-qubits; the corresponding noise operators are
\begin{equation}
    \mathcal{E}_N = \{\hat{E}_a^{(N)} \}_{a=0}^{2^N-1},
    \qquad
    \hat{E}_a^{(N)} = \bigotimes_{j=1}^N \hat{E}_{a_j},
\end{equation}
where $a_j\in {0,1}$ indicates which operator between $\{\hat{E}_0,\hat{E}_1\}=\{\sqrt{p}\,\hat{\id},\sqrt{1-p}\,\hat{\sigma}_\beta\hat{U}_\alpha[\gamma]\}$ acts on the $j$-th qubit. Interestingly, we proved that the QFI of the output state coincides with the QFI of the state before the noise channel $\mathcal{E}$, since $\mathcal{F}_Q[\rhoout] = (\partial_\theta \phi_0)^2 N^2$ when $\partial_\theta \phi_-=0$ as in \eq{eq:GP}.

Quite similar situation, where the noise channel applies after the encoding, has been already discussed in \cite{Lu2015}. In \cite{Lu2015}, the Authors identify the conditions under which $\mathcal{E}$ does not degrade the QFI of the state after the encoding. In particular, Theorem 2 in \cite{Lu2015} states that the channel $\mathcal{E}_N$ preserves the QFI of $\ket{\psi_\theta}$ if and only if
\begin{itemize}
    \item[(i)] for every $\hat{E}_a^{(N)},\hat{E}_b^{(N)} \in \mathcal{E}_N$,
    \begin{equation}
        \bra{\psi_\theta} \left\{ \left(\hat{E}_a^{(N)}\right)^\dagger \hat{E}_b^{(N)}, \Delta\hat{H} \right\} \ket{\psi_\theta} = 0,
    \end{equation}
    where $\Delta \hat{H} := \hat{H} - \braket{\psi_\theta | \hat{H} | \psi_\theta}$;
    \item[(ii)] some coefficients $\{c_a \in \mathbb{C}\}_{a=0}^{2^N-1}$ exist such that
    \begin{equation}
        \sum_a c_a \hat{E}_a^{(N)} \ket{\psi_\theta} = 0
        \quad \implies \quad
        \sum_a c_a \hat{E}_a^{(N)} \hat{H}\ket{\psi_\theta} = 0.
        \label{eq:th_2_robust_condition_2}
    \end{equation}
\end{itemize}
Here, we prove that this theorem is valid in our case when $\partial_\theta \phi_- = 0$.
\begin{proof}
Let us demonstrate the validity of conditions above. 
    \begin{itemize}
        \item Condition (i):\\
        We observe that
        \begin{align}
            &\braket{\psi_\theta | \hat{H} | \psi_\theta} = \frac{1}{2} \left( \bra{+_\alpha^{(N)}} + e^{-i N \phi_0} \bra{-_\alpha^{(N)}} \right) \sum_{j=1}^N \hat{\sigma}_\alpha^{(j)} \left( \ket{+_\alpha^{(N)}} + e^{i N \phi_0} \ket{-_\alpha^{(N)}}\right)\notag \\
            &= \frac{1}{2} \sum_{j=1}^N \left( \bra{+_\alpha^{(N)}} \hat{\sigma}_\alpha^{(j)} \ket{+_\alpha^{(N)}} +  \bra{-_\alpha^{(N)}} \hat{\sigma}_\alpha^{(j)} \ket{-_\alpha^{(N)}} + e^{i N \phi_0}\bra{+_\alpha^{(N)}} \hat{\sigma}_\alpha^{(j)} \ket{-_\alpha^{(N)}} + e^{-i N \phi_0}\bra{-_\alpha^{(N)}} \hat{\sigma}_\alpha^{(j)} \ket{+_\alpha^{(N)}}\right)\notag \\
            &= \frac{1}{2} \sum_{j=1}^N( 1 - 1 + 0 + 0 ) = 0.
            \label{eq:psi_H_psi_zero}
        \end{align}
        Hence, $\Delta \hat{H} = \hat{H}$, such that
        \begin{equation}
            \bra{\psi_\theta} \left\{ \left(\hat{E}_a^{(N)}\right)^\dagger \hat{E}_b^{(N)}, \Delta\hat{H} \right\} \ket{\psi_\theta} = \bra{\psi_\theta}  \left(\hat{E}_a^{(N)}\right)^\dagger \hat{E}_b^{(N)} \hat{H}  \ket{\psi_\theta}  + \bra{\psi_\theta} \hat{H}\left(\hat{E}_a^{(N)}\right)^\dagger \hat{E}_b^{(N)} \ket{\psi_\theta}. 
            \label{eq:condition_1_th_robust_our_channel}
        \end{equation}
        
        When $a = b$, $(\hat{E}_a^{(N)})^\dagger \hat{E}_b^{(N)} \propto \hat{\id}_{2^N}$ as $\mathcal{E}_N$ is a random unitary channel; this implies that both the terms on the right-hand side of \eq{eq:condition_1_th_robust_our_channel} are proportional to $\braket{\psi_\theta | \hat{H} | \psi_\theta}$, which we showed to be zero in \eq{eq:psi_H_psi_zero}. 
        
        When $a \neq b$, $(\hat{E}_a^{(N)})^\dagger \hat{E}_b^{(N)} \ket{\psi_\theta}$ and $(\hat{E}_b^{(N)})^\dagger \hat{E}_a^{(N)} \ket{\psi_\theta}$ are orthogonal to $\hat{H} \ket{\psi_\theta} \propto \ket{\psi_\theta}$, as at least one qubit has been flipped by the operator $(\hat{E}_a^{(N)})^\dagger \hat{E}_b^{(N)}$. As a result, the scalar product between these orthogonal vectors is zero.
        \item
        Condition (ii):\\ 
        The vectors $\{\hat{E}_a^{(N)}\ket{\psi_\theta}\}_{a=0}^{2^N-1}$ are linearly independent, since each operator $\hat{E}_a^{(N)}$ applies a bit-flip-like operation to a distinct subset of qubits, mapping $\ket{\psi_{\rm in}}$ to a vector orthogonal to the states obtained by applying $\hat{E}_b^{(N)}$ for any $b\neq a$. This implies that
        \begin{equation}
            \sum_a c_a \hat{E}_a^{(N)} \ket{\psi_\theta} = 0 
            \quad \iff \quad
            c_a = 0, \,\,\,\forall a \in \{0, \dots, 2^{N}-1\}.
        \end{equation}
        Therefore, the condition in Eq.~\eqref{eq:th_2_robust_condition_2} is trivially satisfied.
    \end{itemize}
\end{proof}

\end{document}